# Observation-driven joint forecasts of urban weather and air pollution across China

Zhou Yang[1], Ke Gui[1,2*], Xutao Zhang[1], Hengheng Zhao[1], Zhaoliang Zeng[1,3], Nanxuan Shang[1], Weijie Li[1], Yu Zheng[1], Lei Li[1], Linchang An[4], Hailin Gui[4], Cong Hua[4], Hong Wang[1], Zhili Wang[1], Yaqiang Wang[1,2], Xiaoye Zhang[1], Huizheng Che[1,*]

[1] State Key Laboratory of Severe Weather Meteorological Science and Technology (LaSW) & Key Laboratory of Atmospheric Chemistry of CMA, Chinese Academy of Meteorological Sciences, Beijing, 100081, China

[2] Qingdao Institute of Marine Meteorology, Chinese Academy of Meteorological Sciences, Qingdao, China

[3] Institute of Artificial Intelligence for Meteorology, Chinese Academy of Meteorological Sciences, Beijing 100081, China

[4] National Meteorological Center, CMA, Beijing, China

* Corresponding authors.

E-mail addresses: guik@cma.gov.cn (K. Gui) and chehz@cma.gov.cn (H. Che)

## Abstract

Timely urban warnings require weather and air-quality forecasts on a common timeline, but operational guidance often comes from separate numerical systems with fixed update cycles. Here we develop an observation-driven residual decomposition graph neural network (RD-GNN) coupling China’s meteorological and air-quality station networks to forecast 14 variables at 2,092 locations for the next 24 h. Evaluation against independent observations showed lower aggregate root-mean-square error than the best available numerical forecast for all 12 comparable variables at every lead time, with mean reductions of 24.4–53.2%. Gains persisted across most stations under extreme heat, high relative humidity, elevated ozone and fine particulate matter concentrations, and low visibility. Removing air-quality inputs and prediction targets degraded all seven shared meteorological targets, supporting joint modelling. The framework enables observation-responsive, station-resolved forecasts that complement physics-based models for coordinated urban environmental warnings.

## Main Text

Cities face multiple and sometimes interacting atmospheric hazards, including heat and humidity extremes, air pollution and poor visibility[1–5]. These hazards have implications for public health, transport and other urban services, making timely forecasts important for coordinated urban warnings[2,4,6,7]. Weather and air pollution are influenced by shared atmospheric processes, including boundary-layer mixing, transport, atmospheric chemistry and aerosol–radiation interactions[1,8–10]. Yet they are commonly forecast through separate operational systems[7–9]. Forecasting them jointly may therefore make better use of information shared across the two domains and provide more coherent guidance at the locations where urban conditions are monitored.

Physics-based weather and atmospheric-composition models remain indispensable, but their operational products are generally issued on fixed production cycles and grids, while station-level applications commonly require interpolation or post-processing[11–13]. Data-driven approaches provide a complementary pathway. Observation-driven models have forecast meteorological variables at stations[11,14], whereas graph-based air-quality models generally use meteorological information to forecast pollutant concentrations or reconstruct pollutant fields[15,16]. Existing studies have therefore advanced weather and air-quality prediction largely along separate pathways, leaving the value of cross-domain observations for joint station-level forecasting insufficiently understood.

Here we develop the residual decomposition graph neural network (RD-GNN), which directly couples China’s national meteorological and air-quality station networks. Using 48 h of recent observations, RD-GNN forecasts 14 weather, visibility, air quality index (AQI) and pollutant variables hourly for the next 24 h at 2,092 monitoring locations. We evaluate the forecasts against five available numerical products using independent observations from 2025, examine performance across lead times, regions and five extreme-condition subsets, and use controlled ablations to assess architectural and cross-domain contributions. At the national aggregate level, RD-GNN achieves lower root-mean-square error (RMSE) than the best available numerical guidance across all comparable variables and lead times, while the ablation experiments indicate that joint inclusion of pollution inputs and prediction targets provides additional predictive value for all shared meteorological targets. These results demonstrate the potential of joint observation-driven forecasting to support coordinated urban weather and air-quality warnings.

# Results

## An observational graph for joint forecasting

RD-GNN represents monitoring locations as nodes in an observational graph and learns context-dependent statistical relationships among stations from recent measurements (Fig. 1). Using 48 h of historical observations, the model produces hourly forecasts of 14 variables for lead times of 1–24 h. The architecture integrates observation-conditioned graph construction, missing-state learning, and graph-based and local temporal forecasting within a shared framework.

Graph representations have previously been used to characterize spatial dependencies in sensor networks and air-quality fields[16,17]. RD-GNN extends this approach by organizing station information across multiple spatial scales. At each forecast initialization, the graph constructor encodes the measurements and availability masks at the final historical time step. It learns directed relationships among stations within predefined distance bands and combines the resulting scale-specific adjacencies through an edge-wise gate. The effective graph therefore varies with the observed atmospheric state, while geographical constraints restrict the candidate connections. Related spatiotemporal imputation and missingness-aware time-series models have demonstrated the value of learning directly from incomplete observational records[18,19]. In RD-GNN, a gated graph-attention module estimates missing inputs, whereas the availability mask preserves recorded values and distinguishes observed from missing entries. Supplementary Fig. 1 shows the geographical distribution of learned connections for a selected forecast initialization.

The decouple blocks separate information shared across stations from station-specific temporal variation[20]. An estimation gate first selects features for a graph-attention branch, which aggregates information through the effective adjacency and generates both a forecast contribution and a reconstruction of the historical representation. Subtracting this reconstruction from the input produces a residual for the local branch. Moving-average decomposition then separates the residual into trend and remaining temporal components, from which temporal mappings generate a local forecast contribution[21]. The two branches provide complementary representations, with the graph branch capturing statistical relationships among stations and the local branch modelling temporal structure that remains specific to each location.

Forecast contributions from the stacked decouple blocks are combined and mapped to the target variables through a shared output head. Weather and air-quality variables are predicted jointly using observational histories from both domains. At each initialization, the input window and effective adjacency can be recomputed when new quality-controlled observations become available. RD-GNN therefore does not require numerical weather or atmospheric-chemistry model integration during inference and supports hourly updates of station-level forecasts. Its end-to-end operational latency depends on the delivery and quality control of observations and on the time required for model inference. In China, estimated typical observation-delivery latencies are approximately 5 min for meteorological data and 30 min for air-quality data. Allowing approximately 1 min for quality control, preprocessing and model inference after both data streams become available gives an estimated end-to-end latency of approximately 31 min.

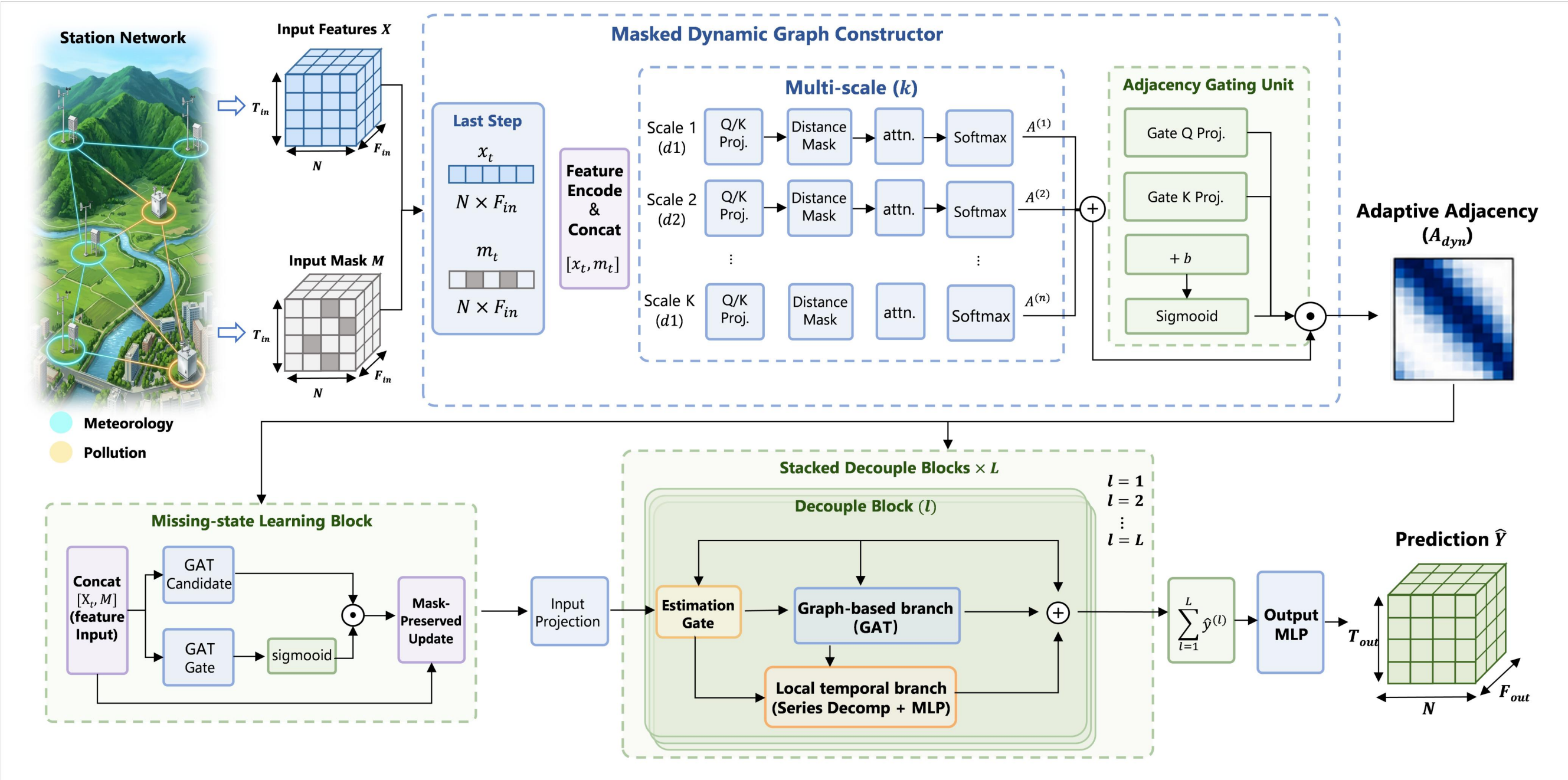

**Fig. 1. RD-GNN architecture for joint weather and air-quality forecasting.** A 48-h sequence of 21 input features and the corresponding availability mask are processed across 2,092 station nodes. The graph constructor learns observation-conditioned connectivity within three distance bands (0–250, 250–500 and 500–1,000 km) and combines the scale-specific adjacencies through an edge-wise gate. Gated imputation preserves observed values while estimating missing status. Four decouple blocks combine graph-based and local temporal branches, and a two-layer output head generates hourly forecasts of 14 variables at lead times of 1–24 h.

## Forecast skill across variables and lead times

We compared RD-GNN with five numerical weather and atmospheric-composition forecasting systems (Supplementary Tables 1 and 2), whose variable coverage differed among products (Fig. 2a). For each of the 12 variables covered by at least one numerical system (excluding AQI and combining the zonal and meridional wind components into a single vector-wind metric), RMSE-based skill was calculated relative to the best available numerical forecast at each lead time (Methods). At the national aggregate level, RD-GNN achieved positive skill in all 288 comparable variable–lead-time combinations (12 variables × 24 lead times), corresponding to lower RMSE than the best available numerical forecast for every evaluated variable and lead time (Fig. 2b–d). AQI, for which no directly comparable numerical forecast was available, was evaluated separately using observation-based metrics.

Mean skill across the 24 lead times ranged from 24.4% for vector wind error to 53.2% for carbon monoxide (CO) (Fig. 2d). Mean skill reached 39.5% for temperature, 38.8% for relative humidity and 46.1% for visibility. For particulate pollutants, the corresponding values were 40.3% for fine particulate matter ($PM_{2.5}$) and 38.2% for particulate matter with aerodynamic diameters ≤10 μm ($PM_{10}$). Among gaseous pollutants, mean skill was 49.1% for sulfur dioxide ($SO_2$), 49.3% for nitrogen dioxide ($NO_2$) and 52.2% for ozone ($O_3$).

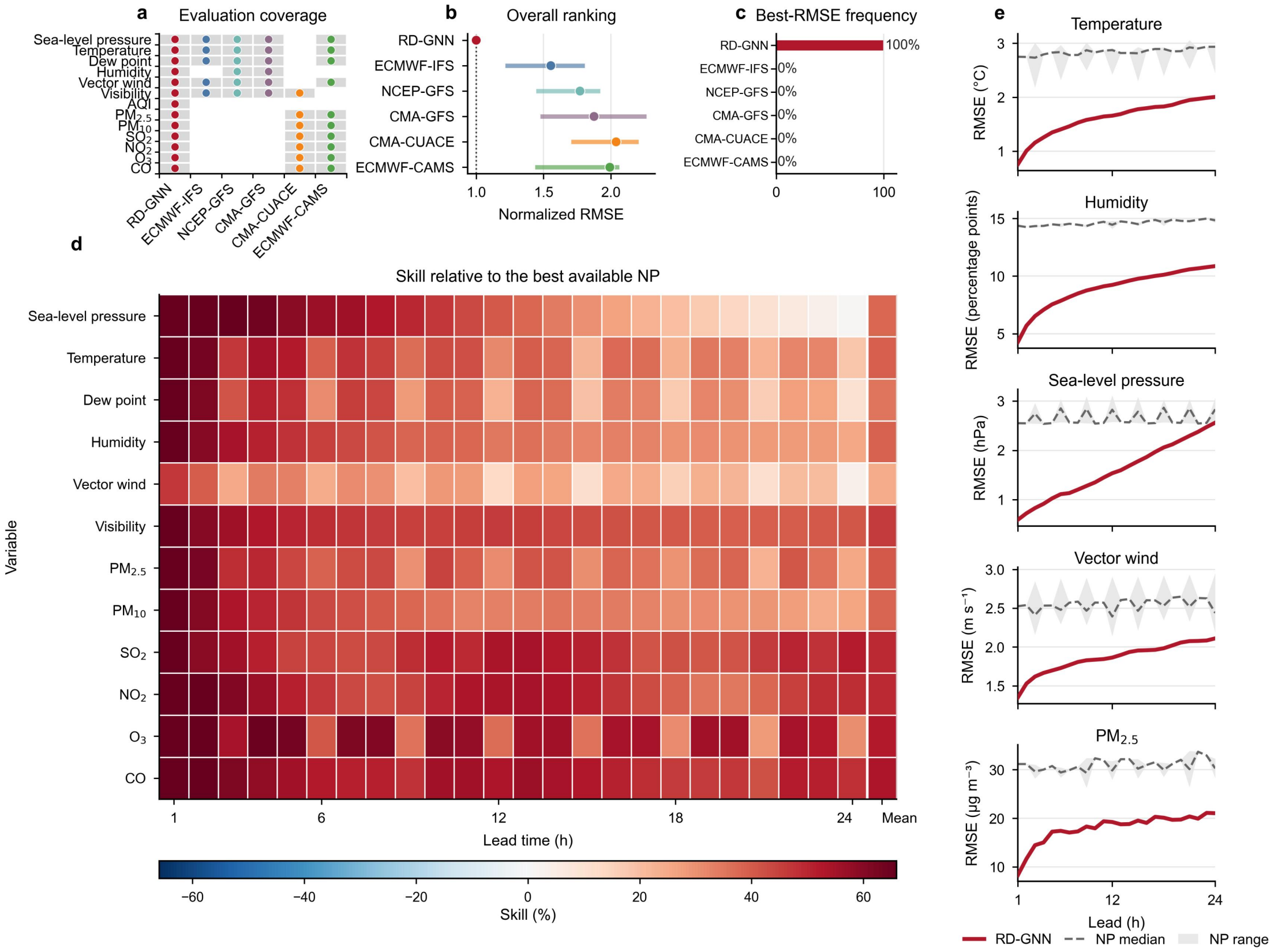

**Fig. 2. Forecasting skill across variables and lead times.** Evaluation is performed over the independent evaluation period in 2025. **a,** Availability of finite RMSE estimates by variable and forecast source. **b,** Mean normalized RMSE across the available variable–lead-time combinations; horizontal bars indicate the 25th–75th percentiles. For each combination, RMSE is normalized by the lowest value among the available sources, including RD-GNN. **c,** Frequency with which each source achieves the lowest RMSE, calculated over the variable–lead-time combinations available for that source. **d,** RMSE-based skill of RD-GNN relative to the best available numerical forecast for each variable–lead-time combination. The mean column shows the arithmetic mean across the 24 lead times. Results are shown for the 12 variables covered by at least one numerical forecasting system. **e,** RMSE trajectories for selected variables. Red lines denote RD-GNN, grey dashed lines denote the median across available numerical products, and shading indicates their minimum–maximum range. RMSE for each source was calculated using the prediction–observation pairs available for that source. Here, NP refers collectively to both numerical weather prediction and numerical atmospheric-composition prediction products.

For most variables, forecast skill declined with increasing lead time, although the rate of decline varied substantially (Fig. 2d,e). Temperature skill decreased from 72.4% at 1 h to 18.0% at 24 h, whereas $PM_{2.5}$ skill decreased from 73.4% to 25.5%. Visibility retained a skill of 40.9% at 24 h. Improvements for $SO_2$, $NO_2$ and CO also persisted, with 24-h skill ranging from 48.4% to 51.5%. By contrast, the advantages for sea-level pressure and vector wind error narrowed to 0.7% and 3.4%, respectively, at 24 h. Thus, the nationally aggregated advantage of RD-GNN remained positive throughout the 24-h forecast horizon, but its magnitude and persistence differed markedly among variables. Supplementary Fig. 2 presents the corresponding variable-specific RMSE trajectories.

## Spatial variation in station-level forecasting skill

RD-GNN achieved positive skill across most of the evaluated station network, although the magnitude of improvement varied spatially (Fig. 3a,b). At each station, a station-level integrated skill score was calculated as the median of the available variable-specific RMSE-based skill scores within the meteorological or air-quality group. Across stations, the median integrated skill was 20.3% for the 2,082 meteorological stations and 41.0% for the 272 stations with mapped air-quality observations and numerical-forecast coverage. Station-level integrated skill was positive at 94.6% of the meteorological stations and at every evaluated air-quality station.

Station-level skill distributions differed substantially among variables (Fig. 3c). Relative humidity and visibility showed widespread improvements, with median skills of 31.0% and 35.5%, respectively, and positive skill at more than 99% of the evaluated stations. Temperature and vector wind error showed greater spatial heterogeneity: their median skills were 14.5% and 14.3%, with positive skill at 82.1% and 85.9% of stations, respectively. Improvements also extended across the evaluated pollutants. Median station-level skill was 33.4% for $PM_{2.5}$ and 35.4% for $PM_{10}$, while $NO_2$, $O_3$ and CO showed positive skill at every evaluated station. Sea-level pressure was the principal exception, with a median skill of −49.7% and positive skill at only 26.6% of stations. Sea-level pressure therefore remained a clear variable-specific limitation despite positive integrated meteorological skill at most stations.

Regional summaries showed pronounced geographical variation in meteorological skill (Fig. 3d and Supplementary Fig. 3). Median integrated skill ranged from 6.6% in Northeast China and 11.7% in North China to 25.3% in Northwest China and 29.7% in Southwest China. Negative integrated skill occurred most frequently in Northeast and North China, at 23.1% and 15.6% of their evaluated meteorological stations, respectively. By contrast, integrated skill was positive at every evaluated meteorological station in Southwest China (Fig. 3e). Integrated air-quality skill was positive at every evaluated station across the six regions, with regional medians ranging from 35.0% in North China to 44.6% in Southwest China. Supplementary Figs. 4–17 show the corresponding variable-specific RMSE and correlation maps.

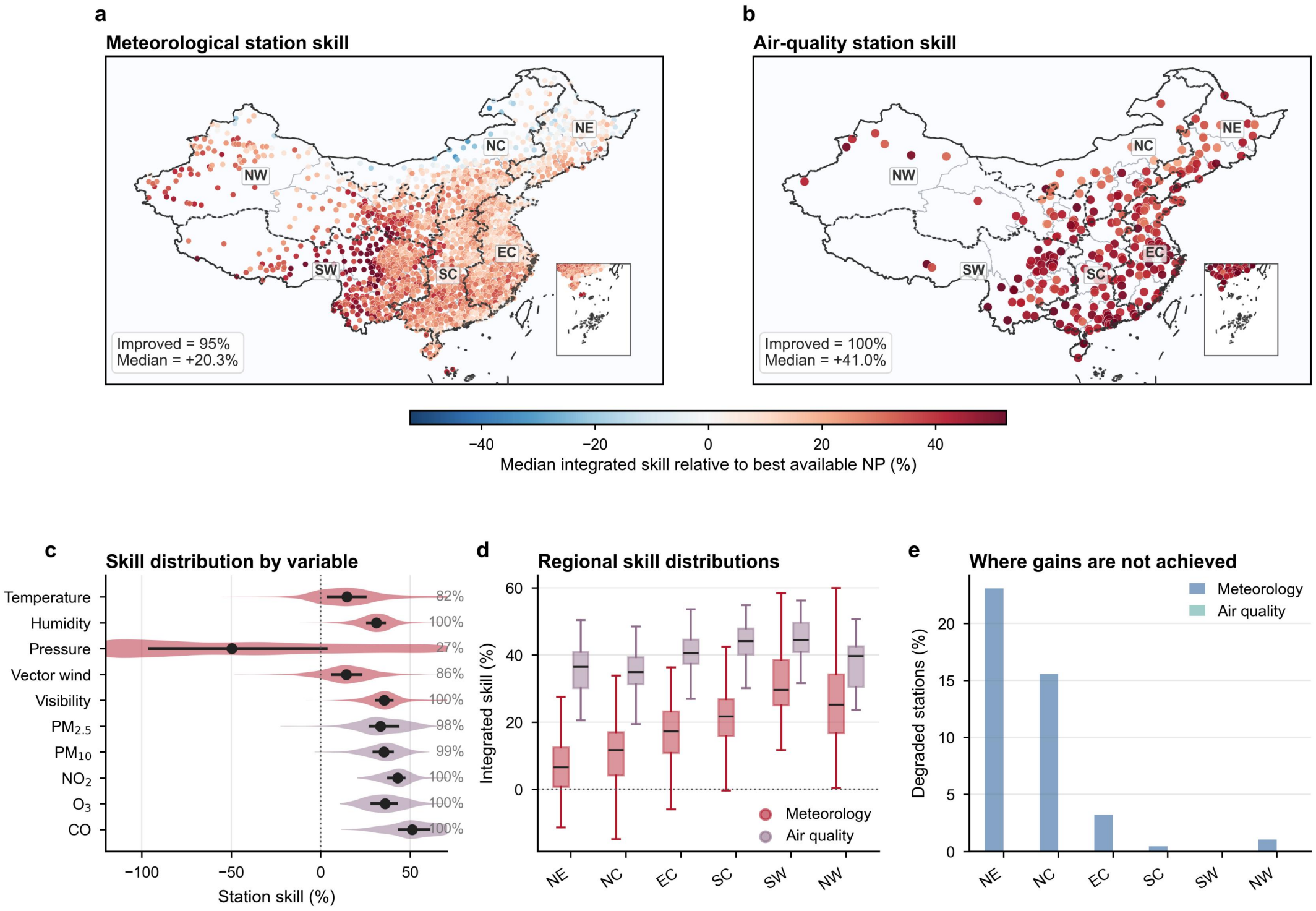

**Fig. 3. Spatial variation in station-level forecast skill**. Results are evaluated over the 2025 evaluation period. **a,b,** Integrated RMSE-based skill at 2,082 meteorological stations **(a)** and 272 stations with mapped air-quality observations **(b)**. Skill is calculated relative to the best available numerical forecast separately for each station and variable; positive values indicate lower RMSE for RD-GNN. Integrated skill is the median of the available variable-specific skill scores within the meteorological or air-quality group at each station. **c,** Station-level skill distributions by variable. Black points denote medians, horizontal lines indicate the 25th–75th percentiles, and percentages indicate the proportion of stations with positive skill. **d,** Regional distributions of integrated skill. Boxes indicate the 25th–75th percentiles, centre lines denote medians, and whiskers extend to the most extreme values within 1.5 times the interquartile range. **e,** Fraction of stations with negative integrated skill in each region. RMSE for each source was calculated using the prediction–observation pairs available at that station. The meteorological and air-quality groups comprise different station sets. Regions in d and e are Northeast China (NE), North China (NC), East China (EC), South Central China (SC), Southwest China (SW) and Northwest China (NW).

## Forecasts of extremes and urban multivariable episodes

Extreme conditions remain challenging for both physics-based and data-driven models, and forecast accuracy in such regimes is often reduced. We therefore evaluated forecast performance for five observation-defined extreme-condition subsets (Fig. 4a–e). High temperature, $O_3$, relative humidity and $PM_{2.5}$ were defined using station-specific 95th percentiles of valid 2025 observations, whereas low visibility was defined as visibility ≤1 km (Methods). Median station-level RMSE-based skill was positive under all five conditions: 9.2% for high temperature, 21.4% for high $O_3$, 39.0% for high relative humidity, 18.4% for high $PM_{2.5}$ and 29.2% for low visibility. Positive skill occurred at 59.9% and 85.2% of the 2,092 stations evaluated for high temperature and high relative humidity, respectively. For high $O_3$ and high $PM_{2.5}$, positive skill occurred at 79.5% and 94.5% of the 273 stations with mapped air-quality observations. Low-visibility skill was positive at 78.4% of the 227 eligible stations. High $PM_{2.5}$ had the largest proportion of stations with positive skill, whereas high relative humidity had the highest median skill.

To connect the nationwide conditional evaluation with targeted city-level analyses, we selected three multivariable urban settings: heat–$O_3$ in Guangzhou, heat–humidity in Beijing and $PM_{2.5}$–visibility in Chengdu. Annual risk-window diagnostics evaluated the primary condition in each setting—high $O_3$, high relative humidity and low visibility, respectively—across all eligible windows in 2025 (Fig. 4f). For each eligible window, magnitude error was defined as the absolute difference between the predicted and observed extrema, and timing error as the absolute difference between their occurrence times; extrema were maxima for $O_3$ and relative humidity and minima for visibility. Relative to the numerical comparator selected for each window on common valid timestamps, mean magnitude error was 58.5% lower for Beijing relative humidity and 71.2% lower for Chengdu low visibility, whereas Guangzhou $O_3$ showed a 6.7% higher mean magnitude error (37.93 versus 35.56 μg $m^{-3}$). Mean timing errors were lower across all three settings by 5.1% for Guangzhou $O_3$, 20.5% for Beijing relative humidity and 41.4% for Chengdu low visibility. Risk-hour hit rate, defined as the fraction of observed risk hours for which the forecast also crossed the relevant threshold, decreased from 59.5% to 57.3% for Guangzhou $O_3$ and increased from 32.3% to 54.7% for Beijing relative humidity. For Chengdu low visibility, however, RD-GNN had a lower risk-hour hit rate than the numerical comparator (11.8% versus 18.2%), despite its lower magnitude and timing errors.

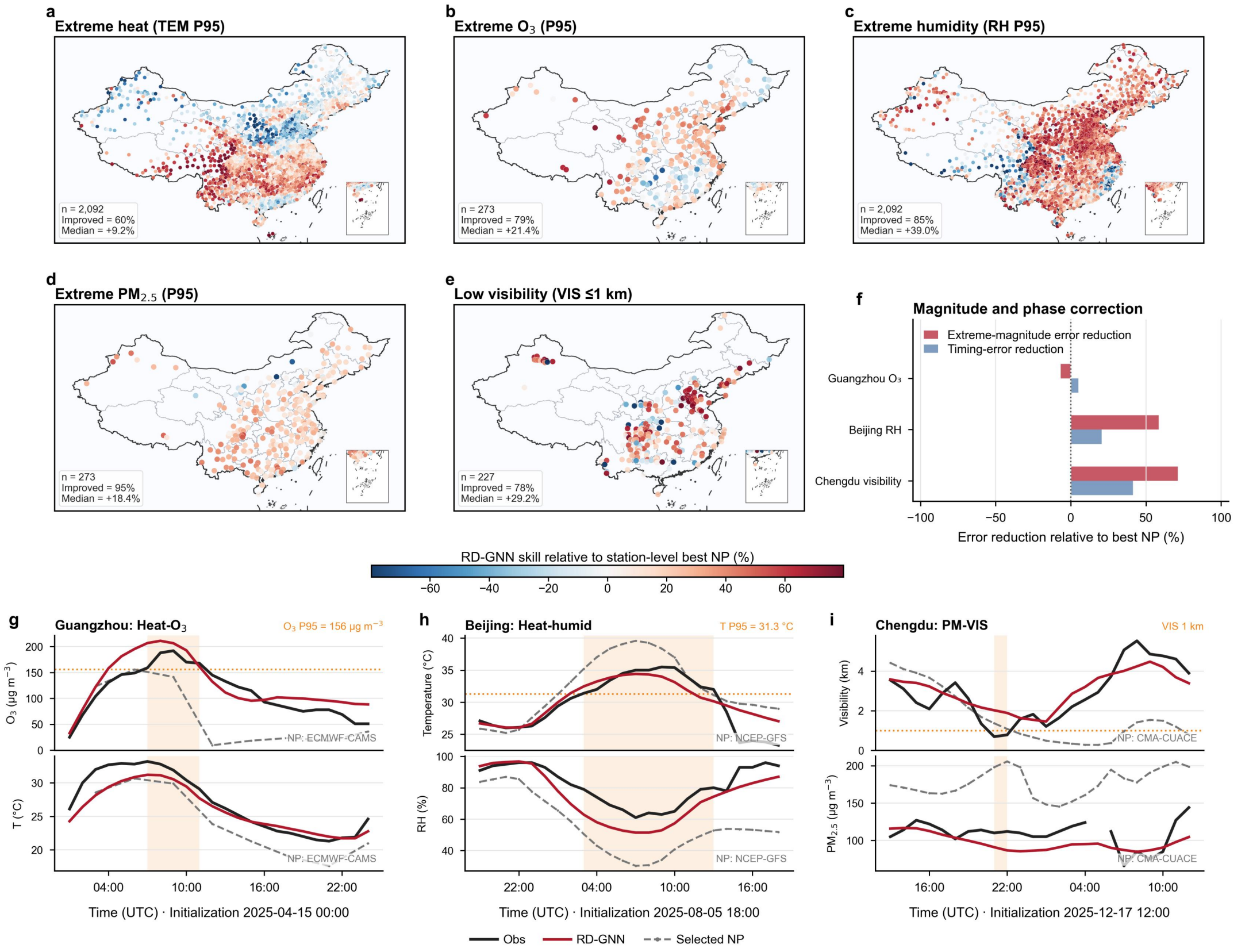

**Fig. 4. Forecast performance under extreme conditions and selected urban episodes.** Results are shown for the 2025 evaluation period. a–e, Station-level RMSE-based skill under **(a)** high temperature, **(b)** high $O_3$, **(c)** high relative humidity, **(d)** high $PM_{2.5}$ and **(e)** low visibility conditions. High-tail conditions are defined using station-specific 95th percentiles of valid 2025 observations; low visibility is defined as visibility ≤1 km. Colours indicate skill relative to the best available numerical forecast, with positive values indicating lower RMSE for RD-GNN. Annotations report the number of evaluated stations, the proportion with positive skill and the median skill. **f,** Relative reductions in mean magnitude and timing errors across eligible 2025 risk windows for Guangzhou $O_3$, Beijing relative humidity and Chengdu low visibility. Magnitude error is the absolute difference between predicted and observed extrema, whereas timing error is the absolute difference between their occurrence times. Within each window, candidate selection and error evaluation are performed over common valid forecast–observation timestamps shared with RD-GNN, using the product with the lowest RMSE as the numerical comparator. **g–i,** Selected 24-h episodes in Guangzhou (**g**; initialized at 00:00 UTC on 15 April 2025), Beijing (**h**; initialized at 18:00 UTC on 5 August 2025) and Chengdu (**i**; initialized at 12:00 UTC on 17 December 2025). The respective variable pairs are $O_3$–temperature, temperature–relative humidity and visibility–$PM_{2.5}$. Black lines denote observations, red lines denote RD-GNN and grey dashed lines denote the numerical comparators—ECMWF-CAMS, NCEP-GFS and CMA-CUACE, respectively. Shading marks periods during which the observed primary variable is at or above the displayed high-tail threshold or, for visibility, at or below the displayed threshold.

We then selected one 24-h forecast for each city to illustrate the corresponding multivariable evolution (Fig. 4g–i). Each episode used a single numerical forecasting system as the comparator for both variables, and RMSE was calculated at times jointly available for observations, RD-GNN and the numerical forecast. The Guangzhou heat–$O_3$ episode was initialized at 00:00 UTC on 15 April 2025. Relative to the Copernicus Atmosphere Monitoring Service global forecast produced by the European Centre for Medium-Range Weather Forecasts (ECMWF-CAMS), RD-GNN reduced $O_3$ RMSE from 68.74 to 25.78 $\mu g\ m^{-3}$ and temperature RMSE from 3.14 to 1.77 °C. Across the common valid times, the RD-GNN $O_3$ peak was closer to the observed magnitude and occurred at the observed peak time, while the ECMWF-CAMS peak occurred 3 h earlier. The Beijing heat–humidity episode was initialized on 5 August 2025. Relative to the Global Forecast System of the US National Centers for Environmental Prediction (NCEP-GFS), RD-GNN reduced temperature RMSE from 3.46 to 2.00 °C and relative-humidity RMSE from 28.24 to 9.55 percentage points. Its temperature-peak timing error was 2 h, as was that of NCEP-GFS. The Chengdu $PM_{2.5}$–visibility episode was initialized on 17 December 2025. Relative to the China Meteorological Administration Unified Atmospheric Chemistry Environment forecasting system (CMA-CUACE), RD-GNN reduced visibility RMSE from 2.19 to 0.73 km and $PM_{2.5}$ RMSE from 73.40 to 19.22 $\mu g\ m^{-3}$. Its predicted visibility minimum occurred 4 h after the observed minimum, compared with 8 h for CMA-CUACE. These selected episodes provide illustrative examples of joint forecasting and complement the nationwide conditional and city-level annual risk-window evaluations. Across each buffered regional plotting view at 6, 12 and 24 h lead times, RD-GNN consistently outperformed the numerical comparators across surrounding stations with finite values for all three sources. Specifically, RD-GNN reduced regional RMSEs relative to ECMWF-CAMS in Guangzhou ($O_3$: 21.38–32.38 versus 34.29–71.16 $\mu g\ m^{-3}$ across 33–34 stations; temperature: 1.34–1.63 versus 2.08–3.54 °C across 180 stations), NCEP-GFS in Beijing (temperature: 0.66–1.50 versus 1.57–3.46 °C; relative humidity: 5.53–12.79 versus 16.94–27.58 percentage points across 54 stations) and CMA-CUACE in Chengdu (visibility: 2.69–4.04 versus 6.98–7.97 km across 332 stations; $PM_{2.5}$: 10.09–17.82 versus 28.28–39.31 $\mu g\ m^{-3}$ across 33–34 stations). Supplementary Figs. 18–20 show the corresponding regional spatial fields for the Guangzhou, Beijing and Chengdu cases, respectively.

## Learned station relationships and component contributions

We examined the effective adjacency for one selected forecast initialization to illustrate the spatial structure and weight distribution of the learned observational connectivity (Fig. 5). After stations were ordered by Morton (Z-order) codes derived from their geographic coordinates, higher-weight connections were concentrated near the diagonal, consistent with an emphasis on geographically neighbouring stations, whereas additional off-diagonal connections indicated the use of broader spatial context (Fig. 5a). The corresponding geographical distribution of these connections is shown in Supplementary Fig. 1. Connectivity counts also varied among stations, indicating heterogeneous learned connectivity across the station network (Fig. 5b). The edge-weight distribution exhibited a dominant peak of weak connections and a broader secondary mode at higher weights, indicating that station relationships were assigned unequal weights (Fig. 5c). For this initialization, these patterns suggest that RD-GNN combined local and broader spatial information while assigning heterogeneous weights to station relationships.

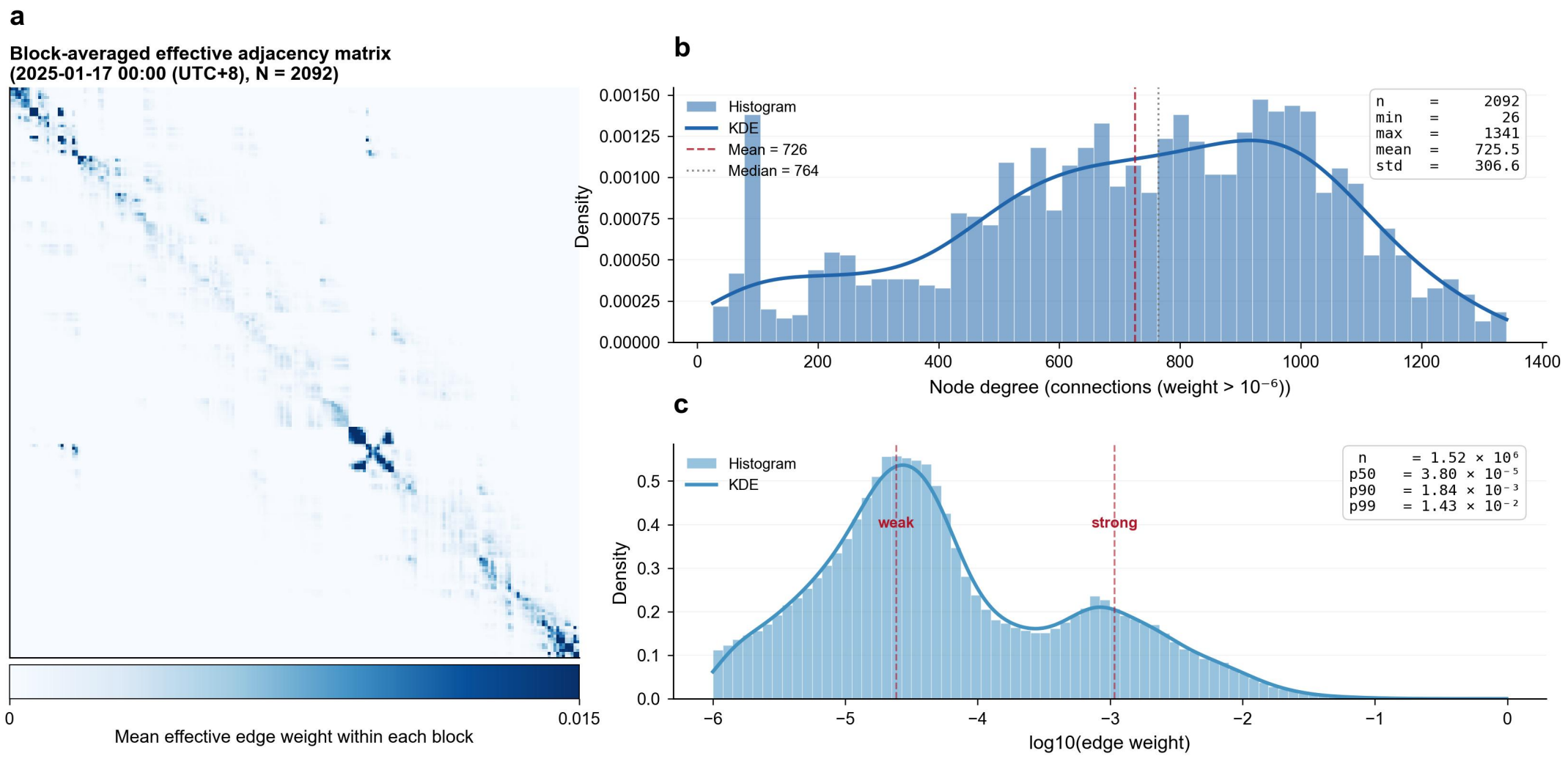

**Fig. 5. Learned observational connectivity for a selected forecast initialization.** The forecast was initialized at 16:00 UTC on 16 January 2025 (00:00 China Standard Time on 17 January; **N = 2,092 nodes**). **a,** Block-averaged effective adjacency after geographical Morton (Z-order) ordering; colour indicates the mean edge weight within each block. **b,** Distribution of node connectivity counts, defined using effective edge weights greater than $10^{-6}$. **c,** Distribution of $\log_{10}$-transformed effective edge weights greater than $10^{-6}$; vertical dashed lines mark the bin centres of the highest-count bins in the lower and upper halves (40 bins each of the 80-bin histogram), corresponding to weak ($\log_{10}$ weight = −4.61) and strong ($\log_{10}$ weight = −2.97) regimes. The effective adjacency represents model-derived predictive associations for this initialization.

Controlled fixed-seed ablations indicated contributions from multiscale spatial structure, dynamic connectivity and adjacency gating (Supplementary Tables 3 and 4), with variable-specific metrics for the full model reported in Supplementary Table 5. Replacing the three distance bands with a single spatial scale increased prediction loss by 3.54% and mean variable-wise relative RMSE by 2.86%. Replacing the dynamic forecasting graph with a static graph increased prediction loss by 2.60%. Removing adjacency gating increased prediction loss by 0.97% and mean variable-wise relative RMSE by 0.22%, supporting its role in modulating learned station relationships. Replacing missing inputs with zeros increased mean variable-wise relative RMSE by 0.71%, whereas removing the imputation update gate increased it by 0.49%. Reducing the number of decouple blocks from four to two decreased the parameter count from 103.29 million to 52.17 million—a reduction of 49.49%—while increasing prediction loss by 1.07% and mean variable-wise relative RMSE by 0.18%. Thus, in this fixed-seed comparison, the two-block configuration provided a lower-parameter alternative with similar aggregate predictive performance.

Joint weather and air-quality modelling provided additional predictive value for the meteorological targets. In a cross-domain ablation on the 2024 validation set, removing all AQI and pollutant input and output channels increased RMSE for each of the seven meteorological targets common to the two configurations, with a mean variable-wise increase of 4.99% (Supplementary Table 6). The increases ranged from 3.24% for visibility to 7.87% for temperature. This controlled comparison indicates that including pollution-related channels benefited meteorological prediction within RD-GNN. However, because the ablation removed both pollutant inputs and pollutant prediction targets, it does not separate input-information effects from those of joint multitask learning or establish causal atmospheric feedbacks.

## Discussion

This study demonstrates a national-scale, observation-driven approach to joint weather and air-quality forecasting at monitoring locations. At the national aggregate level, RD-GNN achieved lower RMSE than the best available numerical guidance for all 12 comparable variables across lead times of 1–24 h. The coupled network covers 2,092 meteorological locations and 273 nodes with mapped air-quality observations, placing weather, visibility and pollution forecasts within a common forecasting framework. This station-resolved framework extends observation-driven forecasting beyond separate weather or pollution tasks[11,15,16] and offers a pathway towards more coordinated guidance for city-relevant environmental conditions.

Observation-driven and physics-based forecasts provide complementary information. Numerical systems represent atmospheric evolution through dynamical, physical and chemical processes and provide spatially continuous guidance beyond the monitoring network[8,9,12,13], whereas RD-GNN extracts short-range predictive relationships directly from recent station observations. Because its input window and observational graph can be updated at each initialization, RD-GNN can generate updated station-level forecasts when new quality-controlled observations become available, without requiring a new numerical-model integration. This refreshability creates the potential for observation-driven forecasting to provide short-range guidance at monitored locations between routine numerical-model cycles.

For cities, the value of joint forecasting lies in placing weather, air pollution and visibility on a common timeline. Such forecasts could provide more coherent information for decisions related to transport, public health and outdoor activities[6,7], particularly when multiple environmental conditions evolve over the same period[1,4,5,22]. The Guangzhou, Beijing and Chengdu analyses illustrate how paired variables can be followed within a common forecast window. The Chengdu analysis further shows that lower continuous errors do not necessarily correspond to more accurate identification of risk periods. Urban forecast evaluation should therefore consider event onset, duration, threshold crossings, missed events and false alarms alongside aggregate forecast skill[23,24]. Application-specific thresholds and metrics developed with urban service providers will be needed to connect station-level performance to coordinated warnings[7].

The principal information constraints of the present framework arise from its reliance on surface observations within the study domain. RD-GNN therefore receives no direct observational information on approaching weather systems or transboundary pollutant transport before their signals enter the domain and does not ingest upper-air observations that characterize atmospheric vertical structure. These information gaps may partly contribute to the decline in skill with lead time and the weak station-level skill for sea-level pressure, although the present experiments do not isolate their effects. Extending the observational graph to surrounding regions, particularly flow-dependent upstream areas, and incorporating upper-air, marine and satellite observations could provide a more complete representation of the evolving atmospheric state[14]. For forecast horizons beyond 24 h, numerical guidance could additionally supply time-evolving three-dimensional background and boundary information, with RD-GNN generating observation-conditioned corrections at monitored locations[25–27]. Nevertheless, this study shows how established monitoring networks can serve as both observational infrastructure and an observation-responsive forecasting layer. The framework provides a testable pathway towards coordinated urban environmental forecasting in other regions with well-developed meteorological and air-quality networks.

## Methods

### Observational data and preprocessing

Hourly meteorological and air-quality observations from 2016 to 2025 were obtained from the National Meteorological Information Center (NMIC) of the China Meteorological Administration and the China National Environmental Monitoring Centre (CNEMC), respectively. Meteorological observations were screened using the quality-control flags supplied by the NMIC, whereas air-quality observations were CNEMC quality-controlled released data (Supplementary Note 1). Stations with an aggregate missing-data fraction below 10% after quality control were retained, resulting in 2,092 meteorological stations and 842 air-quality stations. The meteorological stations were used as graph nodes. For each meteorological node, valid measurements from air-quality stations located within 10 km were averaged at each time step, yielding 273 nodes with mapped air-quality observations.

The model used 21 input features to forecast 14 meteorological, visibility, AQI and pollutant variables. Each sample comprised a 48-h observation window and hourly targets for the subsequent 24 h. Forecast windows were split by year into training (2016–2023), validation (2024) and testing (2025). The complete target and input definitions are provided in Supplementary Note 1.

Station screening and normalization statistics were calculated using the available development period (2016–2024). An availability mask identified valid observations, including the exclusion of records rejected by quality control. Missing normalized inputs were set to zero, with the mask distinguishing these placeholders from valid zero-valued inputs. Predictions were transformed back to their original physical units before evaluation. Supplementary Note 1 details the normalization procedure, feature encoding and time alignment.

## RD-GNN architecture

RD-GNN directly generated hourly forecasts for lead times of 1–24 h from a 48-h observation window and its availability mask. For graph construction, the feature vector and availability mask at the final historical time step were encoded into a representation for each station. Separate query and key projections[28] were used to learn directed station relationships within three distance bands: (0, 250], (250, 500] and (500, 1,000] km. Row-wise softmax normalization produced scale-specific adjacency matrices $A^{(s)}$, which were combined through an edge-wise gate $G$ to obtain the effective adjacency matrix $A$:

$$G_{ij} = \text{sigmoid}\left(Q_g(h_i)^\top K_g(h_j) + b\right),\ A = \left(\sum_s A^{(s)}\right) \odot G.$$

Here, $h_i$ denotes the encoded representation of station $i$, $Q_g$ and $K_g$ are the gate projections, $b$ is a learned bias and $\odot$ denotes element-wise multiplication. In the graph-attention layers, learned attention coefficients were weighted by $A$ before neighbouring features were aggregated[29]. The effective adjacency therefore represents learned predictive associations among stations.

Missing inputs were estimated through gated graph attention while preserving observed entries. Stacked decouple blocks then combined graph-based and local temporal forecasting, with backcast subtraction passing residual information between branches and successive blocks[20]. The local branch used moving-average decomposition to separate trend from residual temporal variation[21]. Forecast contributions were combined and mapped to the 14 targets through a shared output head. Supplementary Note 2 provides the mathematical definitions and network configuration.

## Training and model selection

The training objective combined masked mean absolute errors for the meteorological and air-quality target groups, calculated in normalized units and assigned equal weights. Missing target values were excluded from the loss calculation. An adjacency-gate regularization term was included with a coefficient of $10^{-4}$. Model parameters were optimized using Adam[30] with an initial learning rate of $5 \times 10^{-4}$ and a cosine learning-rate decay schedule[31]. Models were trained for up to 50 epochs, using early stopping with a patience of ten epochs, as specified in Supplementary Note 3. The checkpoint, selected by the lowest prediction loss on the 2024 validation set, was used for the 2025 evaluation. The full model configuration (FULL) used a random seed of 42. Supplementary Note 3 provides the loss definitions, optimization settings, model-selection procedure and computational configuration.

## Numerical benchmarks and forecast matching

RD-GNN forecasts were compared with meteorological forecasts from the ECMWF Integrated Forecasting System (ECMWF-IFS), NCEP-GFS and the China Meteorological Administration Global Forecast System (CMA-GFS) and atmospheric-composition forecasts from CMA-CUACE and ECMWF-CAMS[32–34]. Gridded forecasts were horizontally bilinearly interpolated to station coordinates and converted to the units of the corresponding observations. Pollutant concentrations were expressed in $\mu g\ m^{-3}$, except for CO, which was expressed in $mg\ m^{-3}$. Forecast matching was restricted to initializations at 00:00, 06:00, 12:00 and 18:00 UTC. Each prediction was matched to the observation at its valid time, defined as the initialization time plus the forecast lead time. Product availability varied across variables, stations and initializations. Unprovided lead times of 3-hourly products were left missing without temporal interpolation, and forecasts were aligned by nominal initialization time without issuance-latency offsets (covering 00:00 and 12:00 UTC for ECMWF-IFS, CMA-CUACE and ECMWF-CAMS, and all four 6-hourly cycles for NCEP-GFS and CMA-GFS). Routine evaluation used the valid prediction–observation pairs available for each forecast source; evaluation samples were therefore not necessarily identical across sources. For the selected urban episodes, RMSE was calculated using times with valid observations and predictions from both RD-GNN and the designated numerical comparator. Supplementary Note 4 and Supplementary Tables 1 and 2 provide the processing details, product characteristics and variable coverage.

The best available numerical forecast was defined retrospectively as the available product with the lowest RMSE within each evaluation unit. Evaluation units were variable–lead-time combinations for aggregate skill, variable–station combinations for spatial skill, and condition–station combinations for skill under extreme conditions. For the annual risk-window diagnostics, the numerical comparator was selected separately within each eligible forecast window according to the lowest RMSE.

## Forecast evaluation and extreme-event analysis

RMSE was calculated in physical units using valid prediction–observation pairs. RMSE-based skill quantified the percentage reduction in error relative to the best available numerical forecast:

$$\mathrm{RMSE} = \sqrt{\frac{1}{n}\sum_{k}(\hat{y}_k - y_k)^2},\ \mathrm{skill} = \left(1 - \frac{\mathrm{RMSE}_{\mathrm{RD-GNN}}}{\min_{q \in \mathcal{Q}} \mathrm{RMSE}_q}\right) \times 100\%,$$

Here, n is the number of valid pairs, $\hat{y}_k$ and $y_k$ are the predicted and observed values for pair k, respectively, and $\mathcal{Q}$ denotes the set of available numerical forecast products within the evaluation unit. Positive skill indicates lower RMSE for RD-GNN. Aggregate RMSE and skill were calculated for each variable–lead-time combination, and mean skill was defined as the arithmetic mean across available lead times. Wind-component errors were combined into vector wind error as specified in Supplementary Note 5. At each station, integrated skill was calculated separately for the meteorological and air-quality groups as the median of the available variable-specific skill scores. Regional summaries described the distributions of these station-level scores across six geographic regions. Pearson correlation coefficients quantified temporal association between forecasts and observations. Supplementary Note 5 specifies the aggregation procedures and coverage requirements.

High-temperature, high-$O_3$, high-relative-humidity and high-$PM_{2.5}$ conditions were identified retrospectively using station-specific 95th-percentile thresholds calculated from valid 2025 observations. Low visibility was defined as visibility ≤1 km. Conditional RMSE was calculated using valid forecast–observation pairs for which the observed value met the corresponding single-variable threshold criterion. Annual risk-window diagnostics assessed extreme magnitude, timing and risk-hour hit rate across eligible forecast windows. Three selected urban episodes examined temperature–$O_3$ in Guangzhou, temperature–relative humidity in Beijing and visibility–$PM_{2.5}$ in Chengdu. Supplementary Note 6 provides the diagnostic definitions, threshold inequalities, window eligibility, treatment of missing values and tied extrema, case initializations and regional sampling.

## Graph diagnostics and component ablations

Graph diagnostics characterized the effective adjacency matrix for a single forecast initialization, summarizing node connectivity counts and the distribution of edge weights. Visualizations used the effective adjacency defined above; Supplementary Note 7 specifies the station-ordering, matrix-aggregation and edge-display procedures.

Component contributions were assessed using 13 model configurations, including FULL, with a common random seed of 42, varying spatial scale, dynamic connectivity, adjacency gating, missing-input handling and network depth. Configurations retaining the full set of prediction targets were compared with FULL using variable-specific relative changes in RMSE. Mean relative changes were calculated by averaging these values across the evaluated variables. The no_pollution configuration removed all AQI and pollutant input and output channels and was compared with FULL on the seven meteorological targets shared by both configurations. Supplementary Note 8 and Supplementary Tables 3–6 provide the configuration details and comparison definitions.

## Data availability

Meteorological station observations were obtained from the NMIC (https://data.cma.cn/). Air-quality observations were obtained from the CNEMC (https://www.cnemc.cn/). Numerical benchmarks comprised meteorological forecasts from ECMWF-IFS, NCEP-GFS and CMA-GFS and atmospheric-composition forecasts from CMA-CUACE and ECMWF-CAMS. Information on ECMWF forecast archives is available through the ECMWF archive service (https://www.ecmwf.int/en/forecasts/access-forecasts/access-archive-datasets), and NCEP-GFS products are distributed through the US National Oceanic and Atmospheric Administration National Operational Model Archive and Distribution System (NOAA NOMADS) (https://nomads.ncep.noaa.gov/). CAMS global atmospheric-composition forecasts are available through the Copernicus Atmosphere Data Store (https://ads.atmosphere.copernicus.eu/datasets/cams-global-atmospheric-composition-forecasts). CMA-GFS and CMA-CUACE forecasts were obtained from the NMIC (https://data.cma.cn/).

## Code availability

The code for operational RD-GNN is available at https://github.com/ZhouYang2025/RD-GNN.

## Acknowledgements

We thank the NMIC of CMA for meteorological station observations and the CMA-GFS and CMA-CUACE forecasts, the CNEMC for air-quality observations, the ECMWF for the IFS and CAMS global atmospheric-composition forecasts, and NOAA for NCEP-GFS products. This research was supported by the National Natural Science Foundation of China (U2542218 and 42522509), Shandong Provincial Natural Science Foundation (ZR2026LQX001), Qingdao Institute of Marine Meteorology Construction Project (24-6-1-yfzt-1-hy), and the Youth Innovation Team of China Meteorological Administration (CMA2024QN13).

## Author contributions

K.G. and H.C. conceived the study and led the overall scientific questions. K.G. and Z.Y. trained RD-GNN and analyzed the data. K.G. and H.C. managed and oversaw the research project. Z.Y., K.G., X.Z., H.Z., Z.Z., N.S., W.L., Y.Z., L.L., L.A., and H.G. prepared the data. C.H., H.W., Z.W., Y.W., and X.Y.Z. provided constructive suggestions to improve this study. Z.Y., K.G., and H.C. wrote the paper. All authors gave feedback and contributed to editing the paper.

## Competing interests

The authors declare that they have no competing interests.

# Supplementary Note 1. Data representation and preprocessing

The observational archive described in the Methods was organized on an hourly time axis aligned to China Standard Time (CST, UTC+8). Meteorological observations were derived from the CMA hourly surface dataset (SURF_CHN_MUL_HOR_N archive), with raw UTC timestamps shifted by +8 h to CST. Meteorological quality control used a rejection list on the provider flag fields (Q_PRS, Q_PRS_Sea, Q_TEM, Q_DPT, Q_RHU, Q_WIN_D_Avg_10mi, Q_WIN_S_Avg_10mi and Q_VIS_HOR_10MI): observations flagged as 1 (suspect), 2 (erroneous), 8 (missing) or 9 (not quality-controlled) were set to missing (NaN), whereas other codes (for example, 0, 4 and 7) and entries with missing flags were retained, and no separate numeric sentinel-value table was applied. Hourly quality-controlled air-quality observations were obtained from CNEMC. In this study, entries that were originally missing or non-finite were treated as missing.

The source archive contained 2,407 meteorological stations and 2,016 air-quality stations. The missing-data fraction used for screening was aggregated across variables over the available 2016–2025 record after quality control. For each meteorological station, the mapping used a KDTree built in latitude–longitude coordinates (in degrees) with an approximate search radius of 10/111° (≈0.0901°) to identify neighbouring air-quality stations. Measurements across matched air-quality stations were averaged at each time step, and entries remained missing when matched neighbours were missing (as well as for meteorological nodes without any matched air-quality station). The averaging rule and retained station counts are given in the Methods; nodes without an associated air-quality station retained missing air-quality channels.

The 14 prediction targets were sea-level pressure, air temperature, dew-point temperature, relative humidity, zonal and meridional wind components, horizontal visibility, air quality index (AQI), fine particulate matter with aerodynamic diameters ≤2.5 μm ($PM_{2.5}$), particulate matter with aerodynamic diameters ≤10 μm ($PM_{10}$), sulfur dioxide ($SO_2$), nitrogen dioxide ($NO_2$), ozone ($O_3$) and carbon monoxide (CO). Units were hPa for pressure, °C for temperature and dew point, % for relative humidity, $m\ s^{-1}$ for wind, m for visibility, $\mu g\ m^{-3}$ for particulate matter and gaseous pollutants other than CO, and $mg\ m^{-3}$ for CO; AQI was kept in index units. Inputs additionally included surface pressure, month, day, hour, longitude, latitude and elevation, giving 21 input features. Wind components were derived from wind speed v and meteorological direction θ as $U = -v \sin \theta$ and $V = -v \cos \theta$.

For each station and variable, the mean and standard deviation were calculated from valid 2016–2024 observations within the station-specific 1st–99th percentile interval. Variable-level normalization parameters were then obtained by separately averaging station means and station standard deviations. Observations were transformed as $z = \frac{x-\mu}{\sigma}$, with a standard deviation below $10^{-6}$ replaced by one.

An availability mask M was formed before normalization, with one denoting a valid observed entry and zero denoting a missing entry. Month, day and UTC + 8 hour were encoded as (month − 1)/11, (day − 1)/30 and hour/23, respectively. Longitude, latitude and elevation were min–max scaled over the selected station network. Meteorological timestamps were converted to CST for alignment with air-quality observations; forecast-matching timestamps were expressed in UTC.

## Supplementary Note 2. Architecture and mathematical definitions

The residual decomposition graph neural network (RD-GNN) maps an observation window and its availability mask to station-level forecasts at 24 hourly lead times (Fig. 1 in Main Text). For batch size B and N = 2,092 nodes, inputs and masks have dimensions $B \times 48 \times N \times 21$, and predictions have dimensions $B \times 24 \times N \times 14$. The observational graph is constructed for each sample from the final historical step, and the network combines graph-based imputation with stacked decouple blocks and a shared output head; all lead times are generated directly from the historical inputs.

### Dynamic multiscale observational graph

At node i, the final historical feature vector and its mask were concatenated and encoded by a multilayer perceptron to obtain $h_i$. Each spatial scale s used separate query and key projections[1]. Attention scores were calculated as

$$S_{ij}^{(s)} = \frac{Q_s(h_i)^\top K_s(h_j)}{\sqrt{H}}$$

where H = 256 is the query/key dimension. The graph constructor takes the 42-dimensional concatenated feature–mask vector as input, and the resulting effective adjacency matrix A is constructed once per forward pass and shared across the subsequent modules. Pairwise station distances were computed with the haversine formula using an Earth radius of 6,371 km. The full configuration used three non-overlapping distance intervals — (0, 250], (250, 500] and (500, 1,000] km — and scores outside the corresponding interval were masked before row-wise softmax normalization to produce A(s). Rows without eligible neighbours were set to zero. The scale-specific matrices were combined using the edge-wise gate and effective-adjacency equation defined in the Methods.

Within each graph-attention layer, projected node features also generated learned attention scores[2]. If $p_{ij}$ denotes the row-normalized attention coefficient, adjacency-weighted coefficients were calculated as

$$\alpha_{ij} = \frac{p_{ij} A_{ij}}{\sum_j (p_{ij} A_{ij}) + 10^{-9}}.$$

After dropout, node i aggregated the projected features of nodes j with weights αij, so row i of the matrix specifies the weights with which node i receives information from other nodes. Graph-attention blocks projected flattened time–feature representations to the hidden dimension, applied graph-attention and feed-forward residual layers with layer normalization, and projected the result back to the required temporal representation.

## Mask-preserving imputation

Two graph-attention branches received the concatenated inputs and masks; one generated candidate values C and the other an update gate U through a sigmoid transformation. The completed input was

$$X_{\text{fill}} = M \odot X + (1 - M) \odot [U \odot C + (1 - U) \odot X].$$

Observed entries were preserved by M, while candidate replacements were applied only to missing entries.

## Residual decomposition and forecast generation

Each decouple block used an estimation gate–generated by a gated recurrent unit[3] followed by a multilayer perceptron and sigmoid–to select features for the graph-based branch. This branch produced a backcast representation and a 24-step forecast contribution. The backcast was passed through a rectified linear unit and subtracted from the block input, and layer normalization produced the residual representation for the local temporal branch[4].

The local branch separated this residual into a moving-average trend and a remainder[5]. The moving average used a kernel of five, stride one and symmetric zero-padding of two. Temporal linear mappings and two-layer multilayer perceptrons projected the trend and remainder components, respectively, into 48-step backcast and 24-step forecast representations. Graph-based and local forecast contributions were added within each block, and the residual after local backcast subtraction passed to the next block. Contributions from all blocks were summed and mapped to the 14 targets by the output head.

The full configuration (FULL) used four decouple blocks, a hidden dimension of 256, two graph-based forecasting backbone layers, four attention heads and dropout of 0.1. The output head mapped 256 hidden channels to 512 channels, applied a rectified linear unit and projected to 14 targets.

## Supplementary Note 3. Training objective and implementation

Training used a masked mean absolute error (MAE) in normalized units, calculated separately for meteorological and air-quality targets. For target group g,

$$L_g = \frac{\sum_{b,t,i,f \in g} M_{btif}^{y} \left| \widehat{Y}_{btif} - Y_{btif} \right|}{\max \left( \sum_{b,t,i,f \in g} M_{btif}^{y}, 1 \right)},$$

where $M^y$ denotes target availability, b, t and i index samples, forecast leads and stations, respectively, and f indexes features in target group g. $\hat{Y}$ and Y denote normalized predictions and targets. The meteorological and air-quality groups have equal weights. The objective was

$$L = L_{\text{meteo}} + L_{\text{air}} + 10^{-4} \text{mean}(|G|).$$

Models were optimized with Adam[6] at a learning rate of $5 \times 10^{-4}$, with $\beta1 = 0.9$, $\beta2 = 0.999$, $\varepsilon = 10^{-8}$ and weight decay $3 \times 10^{-7}$. The learning-rate schedule used cosine decay[7] with a minimum ratio of 0.001. For the full model, the maximum training duration was 50 epochs with an early-stopping patience of ten; a checkpoint was updated when the selection loss strictly improved, and equal losses reset the early-stopping counter. The full model used seed 42, a batch size of four per graphics processing unit (GPU), bfloat16 arithmetic and DeepSpeed Zero Redundancy Optimizer (ZeRO) stage 1[8], and was trained on eight NVIDIA L40 GPUs with Python 3.10.14, PyTorch 2.6.0+cu124[9], DeepSpeed 0.19.0 and NumPy 1.26.4[10].

## Supplementary Note 4. Numerical forecast processing and matching

RD-GNN forecasts were compared with meteorological products from the European Centre for Medium-Range Weather Forecasts Integrated Forecasting System (ECMWF-IFS), the US National Centers for Environmental Prediction Global Forecast System (NCEP-GFS) and the China Meteorological Administration Global Forecast System (CMA-GFS), and atmospheric-composition products from the China Meteorological Administration Unified Atmospheric Chemistry Environment system (CMA-CUACE) and the Copernicus Atmosphere Monitoring Service global forecasting system (ECMWF-CAMS)[11–13]. Product coverage differed among target variables, initialization times and stations. Product characteristics and configured variable coverage are summarized in Supplementary Tables 1 and 2.

Gridded numerical forecast fields were linearly interpolated to station coordinates using a regular-grid interpolator. Temperature and dew point were converted from kelvin to degrees Celsius, and pressure from pascals to hectopascals. Pollutant concentrations from ECMWF-CAMS and CMA-CUACE were standardized to $\mu g\ m^{-3}$ for $PM_{2.5}$, $PM_{10}$, $NO_2$, $O_3$ and $SO_2$, and $mg\ m^{-3}$ for CO. During upstream CAMS preprocessing, near-surface air density was estimated using the dry-air approximation:

$$\rho = \frac{p_s}{R_d T_{2\mathrm{m}}},\ R_{\mathrm{d}} = 287.058\ \mathrm{J\ kg^{-1}\ K^{-1}}.$$

Here, surface pressure $p_s$ is expressed in Pa, 2-m temperature $T_{2m}$ in K and density $\rho$ in $kg\ m^{-3}$. Particulate-matter concentrations were converted from $kg\ m^{-3}$ to $\mu g\ m^{-3}$ as

$$C_{\mathrm{PM}}^{(\mu\mathrm{g\ m^{-3}})} = 10^9 C_{\mathrm{PM}}^{(\mathrm{kg\ m^{-3}})}.$$

For gaseous species, mass mixing ratios q in $kg\ kg^{-1}$ were converted to mass concentrations using

$$C_x^{(\mu\mathrm{g\ m^{-3}})} = 10^9 q_x \rho,\ x \in \{\mathrm{NO_2}, \mathrm{O_3}, \mathrm{SO_2}\},$$

and

$$C_{\mathrm{CO}}^{(\mathrm{mg\ m^{-3}})} = 10^6 q_{\mathrm{CO}} \rho.$$

Missing products and unavailable target fields remained missing during the forecast-matching procedure described in the Methods.

## Supplementary Note 5. Evaluation metrics and spatial summaries

Forecast errors were evaluated in physical units after inverse normalization. RMSE quantified the magnitude of prediction errors[14]. The RMSE and numerical-forecast-relative skill formulas are given in the Methods. The additional aggregation and coverage rules are specified below.

Zonal and meridional wind errors were combined into vector wind error (VWE) as $VWE = \sqrt{RMSE_U^2 + RMSE_V^2}$ from the separately computed component RMSEs. Combining the two wind targets yielded 13 displayed evaluation variables, 12 of which had numerical comparators; AQI-only rows were distinguished from variable–lead rows with numerical-forecast coverage. For the normalized-RMSE panel, each source’s RMSE for a variable–lead-time combination was divided by the lowest available RMSE for that combination across all displayed sources including RD-GNN, which is a different normalization from numerical-forecast-relative skill.

For the integrated station skill defined in the Methods, the meteorological group comprised sea-level pressure, temperature, dew point, relative humidity, VWE and visibility; the air-quality group comprised $PM_{2.5}$, $PM_{10}$, $SO_2$, $NO_2$, $O_3$ and CO. Stations were assigned to Northeast, North, East, South Central, Southwest or Northwest China by intersection with the regional polygons. Finite skill and a successful regional assignment were both required, leaving 2,082 meteorological and 272 air-quality nodes. The remaining 10 meteorological nodes and 1 air-quality node fell outside the six regional boundary polygons and were excluded from the regional summaries. The six-region boundaries were obtained from the OSGeo China data portal (https://osgeo.cn/data/dcbe8/).

## Supplementary Note 6. Extreme events and urban episodes

The station-specific extreme thresholds were defined as described in the Methods. High-tail event rows satisfied observation $\geq$ threshold, and low-visibility rows satisfied visibility $\leq$1,000 m. Each forecast source retained its available valid pairs within these observed-condition subsets. Extreme-skill maps retained stations whose number of unique valid verification timestamps with valid RD-GNN–observation pairs was at least the ceiling of 5% of the maximum station count for the corresponding hazard (including low visibility, VIS $\leq$ 1,000 m).

Annual risk-window diagnostics were calculated for $O_3$ at Guangzhou-associated station 59481, relative humidity at Beijing-associated station 54515 and visibility at Chengdu-associated station 56391. Each initialization defined a forecast window of up to 24 h. Eligible numerical products were required to have at least six common valid timestamps with both observations and RD-GNN within the window; candidate products were ranked by window RMSE calculated over the timestamps jointly available across observations, RD-GNN and all eligible candidates, and the lowest-RMSE product was selected independently for each window. Windows were retained only if at least one observed risk hour occurred within the common valid timestamps shared by observations, RD-GNN and the selected numerical product (yielding 141, 249 and 140 eligible windows for Guangzhou $O_3$, Beijing relative humidity and Chengdu visibility, respectively). Magnitude error was the absolute difference between predicted and observed extrema, and timing error was the absolute difference between their lead hours. Visibility used minima and the other variables used maxima; ties were resolved by selecting the earliest occurrence. Extrema were calculated over that identical set of common valid timestamps shared by observations, RD-GNN and the selected numerical product. Errors were averaged over eligible windows, and relative error reduction was calculated as 100 $\times$ (1 $-$ mean RD-GNN error/mean numerical-forecast error).

Risk-hour hit rate was the fraction of observed forecast-window risk hours (within the common valid timestamps of each eligible window) for which the prediction also met the corresponding threshold criterion. Counts were accumulated across initialization windows, so a valid time could contribute more than once (yielding 499, 975 and 347 observed forecast-window risk hours for Guangzhou $O_3$, Beijing relative humidity and Chengdu visibility, respectively). This measure describes risk-hour overlap and was evaluated separately from extreme magnitude and timing errors.

The selected urban episodes were initialized at 00:00 UTC on 15 April 2025 for Guangzhou, 18:00 UTC on 5 August 2025 for Beijing and 12:00 UTC on 17 December 2025 for Chengdu. The variable pairs were $O_3$ and temperature, temperature and relative humidity, and visibility and $PM_{2.5}$, respectively. The three forecast windows were selected manually and evaluated using the full configuration. Common valid-time counts for the primary and accompanying variables were 8/8, 24/24 and 24/23, respectively. Episode shading marked observed primary-variable values at or above the displayed high-tail threshold, or at or below the low-visibility threshold.

The regional episode maps show the corresponding station fields at 6, 12 and 24 h. Regional RMSE used stations inside each plotting view with finite observations, RD-GNN predictions and the fixed numerical comparator. The plotting views were defined from buffered administrative bounds and could include surrounding stations. These maps describe station fields within the selected regional forecast scenes.

## Supplementary Note 7. Effective adjacency diagnostics

The effective-adjacency diagnostic used one FULL forecast sample labelled 00:00 CST on 17 January 2025, corresponding to 16:00 UTC on 16 January. The sample contained 2,092 nodes. For the effective adjacency A defined above, stations were ordered by Morton codes computed from latitude and longitude normalized to 16-bit integers, and the same ordering was applied to rows and columns. The ordered matrix was partitioned along both rows and columns into 200 contiguous station groups (10–11 stations per group), yielding 200 × 200 blocks whose arithmetic means formed the heatmap, with the colour limit set at the 99.5th percentile of positive block means. Node connectivity counts were defined as $d_i = \sum_j 1\left(A_{ij} > 10^{-6}\right)$, and edge-weight distributions used $\log_{10}$-transformed values above the same threshold. The node-count histogram used 50 bins with a Gaussian kernel density estimate (KDE) bandwidth of 0.3, and the edge-weight histogram used 80 bins with a bandwidth of 0.15. In Fig. 5c, the summary box reports the total edge count (n) and the 50th, 90th and 99th percentiles (p50, p90 and p99), and the weak (−4.6138) and strong (−2.9654) vertical dashed lines indicate the centres of the highest-count bins within the first 40 and last 40 histogram bins, respectively. The geographic map in Supplementary Fig. 1 shows the 508,426 effective edges with weights greater than $10^{-4}$.

## Supplementary Note 8. Component ablations

The ablation suite comprised 13 configurations, including FULL, with a random seed of 42 under the same data-partition and training framework (Supplementary Table 3). The full configuration used dynamic imputation and forecast connectivity, three distance intervals, adjacency gating, learned gated imputation, four decouple blocks and two graph-based forecasting backbone layers. Ablations varied spatial scale, dynamic connectivity, adjacency gating, missing-input handling, block depth and backbone depth. All models were trained on 2016–2023 data. Checkpoints were selected by minimum prediction loss on the 2024 validation set. The ablation variants used an early-stopping patience of 10 epochs. Epoch numbering starts at zero.

Full-target configurations were compared using prediction loss and variable-wise relative RMSE (Supplementary Table 4). For each variable, relative RMSE change was calculated as $100 \times (\mathrm{RMSE}_{\mathrm{configuration}}/\mathrm{RMSE}_{\mathrm{FULL}} - 1)$, and these percentage changes were averaged across variables. Full-model physical-unit metrics are provided in Supplementary Table 5. These model-selection summaries use a different aggregation from the numerical-forecast-matched forecast evaluation. The no_pollution configuration removed AQI and six pollutant input and output channels, leaving 14 input features and seven meteorological targets. Its comparison with FULL used the shared meteorological targets (Supplementary Table 6). All ablation differences describe the recorded single-seed runs.

**Supplementary Table 1. Numerical forecast products used for station-level evaluation.**

| Product | Provider and system | Grid spacing | Initialization (UTC) | Output interval within 24 h | References |
| --- | --- | --- | --- | --- | --- |
| ECMWF-IFS | ECMWF; Integrated Forecasting System | 0.1° × 0.1° | 00, 12 | 3 h | Wedi et al. (2015)[15] |
| NCEP-GFS | NOAA/NCEP; Global Forecast System | 0.25° × 0.25° | 00, 06, 12, 18 | 1 h | Harris et al. (2021)[16] |
| CMA-GFS | China Meteorological Administration; GRAPES global forecast system | 0.125° × 0.125° | 00, 06, 12, 18 | 3 h | Shen et al. (2023)[11] |
| CMA-CUACE | China Meteorological Administration; CUACE-Haze (local archive labelled 3.0) | 0.1° × 0.1° | 00, 12 | 1 h | Zhou et al. (2012)[12] |
| ECMWF-CAMS | Copernicus CAMS global atmospheric composition forecasts, implemented by ECMWF | 0.4° × 0.4° | 00, 12 | 3 h | Peuch et al. (2022)[17] |

**Supplementary Table 2. Variables configured for comparison with numerical forecast products.**

| Variable | Unit | ECMWF-IFS | NCEP-GFS | CMA-GFS | CMA-CUACE | ECMWF-CAMS |
| --- | --- | --- | --- | --- | --- | --- |
| Sea-level pressure | hPa | Y | Y | Y | – | Y |
| 2 m temperature | °C | Y | Y | Y | – | Y |
| Dew-point temperature | °C | Y | Y | Y | – | Y |
| Relative humidity | % | – | Y | Y | – | – |
| 10 m zonal wind | $m\ s^{-1}$ | Y | Y | Y | – | Y |
| 10 m meridional wind | $m\ s^{-1}$ | Y | Y | Y | – | Y |
| Horizontal visibility | m | Y | Y | Y | Y | – |
| Air-quality index | dimensionless | – | – | – | – | – |
| $PM_{2.5}$ | $µg\ m^{-3}$ | – | – | – | Y | Y |
| $PM_{10}$ | $µg\ m^{-3}$ | – | – | – | Y | Y |
| $SO_2$ | $µg\ m^{-3}$ | – | – | – | Y | Y |
| $NO_2$ | $µg\ m^{-3}$ | – | – | – | Y | Y |
| $O_3$ | $µg\ m^{-3}$ | – | – | – | Y | Y |
| CO | $mg\ m^{-3}$ | – | – | – | Y | Y |

Note: Y = configured for evaluation; – = not configured. AQI had no numerical comparator.

**Supplementary Table 3. Ablation configurations.**

| Experiment | Primary change | Task scope |
| --- | --- | --- |
| Full | Dynamic imputation and forecast graphs; three scales; graph gate; gated imputation; four decouple blocks; two graph-attention backbone layers | Meteorology + pollution |
| Static_both | Both graphs static; graph gate disabled | Meteorology + pollution |
| Static_imputation | Only imputation graph static | Meteorology + pollution |
| Static_forecast | Only forecast graph static | Meteorology + pollution |
| Single_scale | Scales [250, 500, 1000] replaced by [1000] | Meteorology + pollution |
| No_graph_gate | Graph gate and associated sparse regularization disabled | Meteorology + pollution |
| Zero_fill | Gated learned imputation replaced by zero filling | Meteorology + pollution |
| No_update_gate | Candidate imputation retained; update gate removed | Meteorology + pollution |
| Blocks_1 | One decouple block | Meteorology + pollution |
| Blocks_2 | Two decouple blocks | Meteorology + pollution |
| Adv_layers_0 | No graph-attention backbone layers | Meteorology + pollution |
| Adv_layers_1 | One graph-attention backbone layer | Meteorology + pollution |
| No_pollution | Pollution inputs and targets removed | Seven meteorological targets |

Note that all runs used seed 42. Standard full-target runs used 21 inputs and 14 targets; the no_pollution run removed AQI and the six pollutants from both inputs and targets, leaving 14 inputs and seven meteorological targets.

**Supplementary Table 4. Ablation results on the 2024 validation set.**

| Rank | Experiment | Best epoch | Prediction loss | Loss change vs FULL | Mean relative RMSE change | Parameters (millions) |
|---|---|---|---|---|---|---|
| 1 | Full | 19 | 0.6941 | 0.00% | 0.00% | 103.29 |
| 2 | No_update_gate | 16 | 0.6973 | +0.47% | +0.49% | 103.14 |
| 3 | Static_imputation | 9 | 0.6998 | +0.82% | +0.47% | 103.29 |
| 4 | No_graph_gate | 10 | 0.7008 | +0.97% | +0.22% | 103.16 |
| 5 | Zero_fill | 14 | 0.7012 | +1.03% | +0.71% | 102.99 |
| 6 | Blocks_2 | 18 | 0.7015 | +1.07% | +0.18% | 52.17 |
| 7 | Adv_layers_1 | 6 | 0.7021 | +1.16% | +0.52% | 76.75 |
| 8 | Blocks_1 | 10 | 0.7102 | +2.32% | +0.94% | 26.61 |
| 9 | Static_both | 14 | 0.7104 | +2.35% | +2.14% | 102.69 |
| 10 | Adv_layers_0 | 6 | 0.7116 | +2.53% | +2.45% | 50.22 |
| 11 | Static_forecast | 18 | 0.7121 | +2.60% | +2.16% | 103.29 |
| 12 | Single_scale | 8 | 0.7187 | +3.54% | +2.86% | 103.03 |

Note that ordering is based on validation prediction loss at each run’s selected epoch. These model-selection metrics are distinct from the 2025 forecast-evaluation aggregates in the main figures, and all differences are descriptive results from one random seed. Prediction loss is displayed to four decimal places; relative changes and rankings are based on unrounded values.

**Supplementary Table 5. Full-model errors by variable on the 2025 holdout test set.** The epoch 19 checkpoint was selected on the 2024 validation set. Errors were pooled over all 24 forecast lead times in 6,714 windows using only observations marked valid by the mask. MAE and RMSE have the units specified in the first column; mean square error (MSE) has the corresponding squared units.

| Variable and error unit | MAE | MSE | RMSE |
| --- | --- | --- | --- |
| AQI (index units) | 11.56 | 663.7 | 25.76 |
| CO (mg $m^{-3}$) | 0.1054 | 0.03411 | 0.1847 |
| Dew-point temperature (°C) | 1.295 | 3.768 | 1.941 |
| $NO_2$ (μg $m^{-3}$) | 5.251 | 67.41 | 8.210 |
| $O_3$ (μg $m^{-3}$) | 12.09 | 285.6 | 16.90 |
| $PM_{10}$ (μg $m^{-3}$) | 15.14 | 1,924 | 43.86 |
| $PM_{2.5}$ (μg $m^{-3}$) | 8.235 | 332.8 | 18.24 |
| Sea-level pressure (hPa) | 1.125 | 2.797 | 1.672 |
| Relative humidity (percentage points) | 6.268 | 82.25 | 9.069 |
| $SO_2$ (μg $m^{-3}$) | 1.817 | 23.92 | 4.891 |
| Temperature (°C) | 1.170 | 2.706 | 1.645 |
| Zonal wind (m $s^{-1}$) | 0.9349 | 1.754 | 1.324 |
| Visibility (m) | 3,570 | $3.261 \times 10^7$ | 5,711 |
| Meridional wind (m $s^{-1}$) | 0.9271 | 1.742 | 1.320 |

Note that metrics were calculated after inverse transformation. Units are hPa for sea-level pressure, °C for temperature and dew-point temperature, % for relative humidity, m $s^{-1}$ for wind components, m for visibility, μg $m^{-3}$ for $PM_{2.5}$, $PM_{10}$, $SO_2$, $NO_2$ and $O_3$, mg $m^{-3}$ for CO, and index units for AQI.

**Supplementary Table 6. Meteorological RMSE for FULL and no_pollution on the 2024 validation set.** Relative changes were calculated before rounding. The mean gives equal weight to the seven variables.

| Variable and error unit | FULL RMSE | No_pollution RMSE | Relative RMSE change |
| --- | --- | --- | --- |
| Dew-point temperature (°C) | 1.766 | 1.873 | +6.11% |
| Sea-level pressure (hPa) | 1.635 | 1.698 | +3.80% |
| Relative humidity (percentage points) | 8.760 | 9.191 | +4.92% |
| Temperature (°C) | 1.583 | 1.708 | +7.87% |
| Zonal wind ($m\ s^{-1}$) | 1.258 | 1.322 | +5.05% |
| Visibility (m) | 5,620 | 5,802 | +3.24% |
| Meridional wind ($m\ s^{-1}$) | 1.252 | 1.301 | +3.93% |
| Mean | — | — | +4.99% |

Note that the No_pollution configuration removed pollution inputs and prediction targets. The comparison measures the change in meteorological forecast error between the joint and meteorology-only configurations.

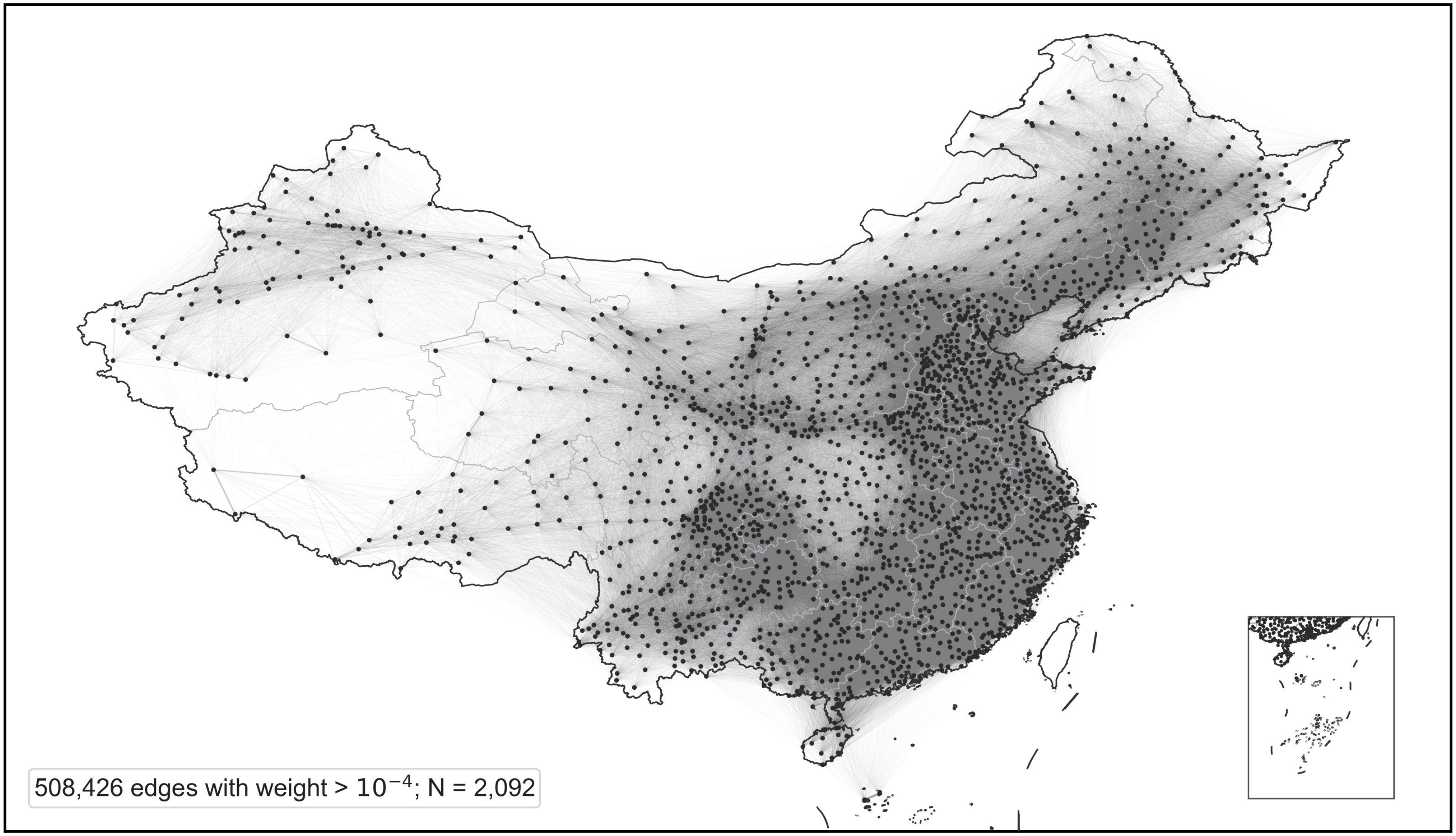

**Supplementary Fig. 1. Geographic distribution of learned observational connectivity.** The 508,426 effective edges with weights greater than $10^{-4}$ are shown for the forecast initialized at 16:00 UTC on 16 January 2025 (00:00 on 17 January CST; N = 2,092 nodes), corresponding to **Fig. 5**. Points mark station nodes, and lines represent model-derived predictive associations.

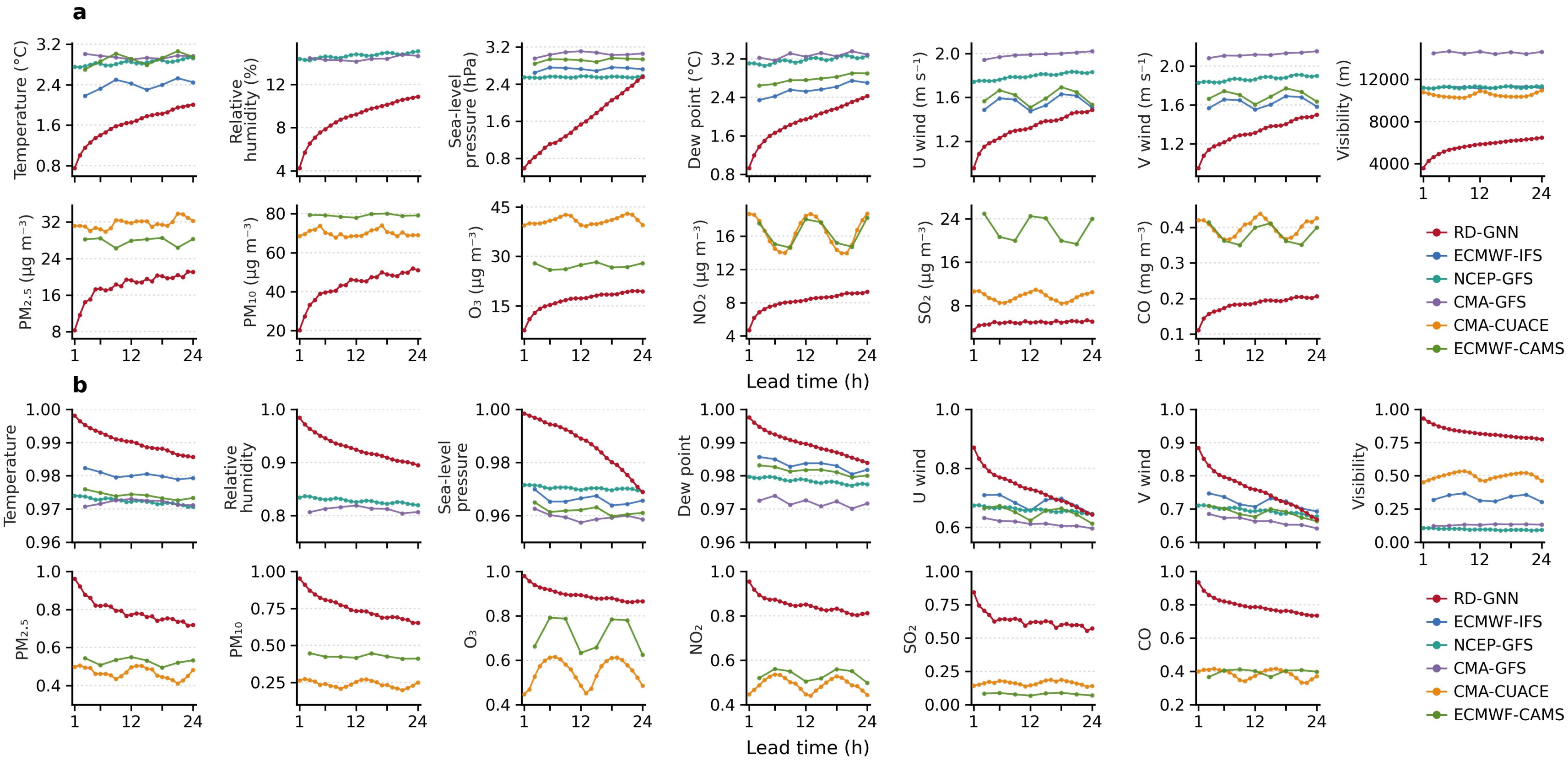

**Supplementary Fig. 2. Forecast error and correlation across variables and lead times. a**, Root-mean-square error (RMSE) for the seven meteorological (top) and six pollutant (bottom) variables. **b,** Pearson correlation coefficients (r) for the same variables in the same order. Curves show lead times of 1–24 h for 13 variables, with zonal (U) and meridional (V) wind components plotted separately. Lines denote RD-GNN and the numerical products available for each variable, as indicated in the legend. Metrics were calculated using the prediction–observation pairs available for each source. The Air Quality Index (AQI) is evaluated in **Supplementary Fig. 4**.

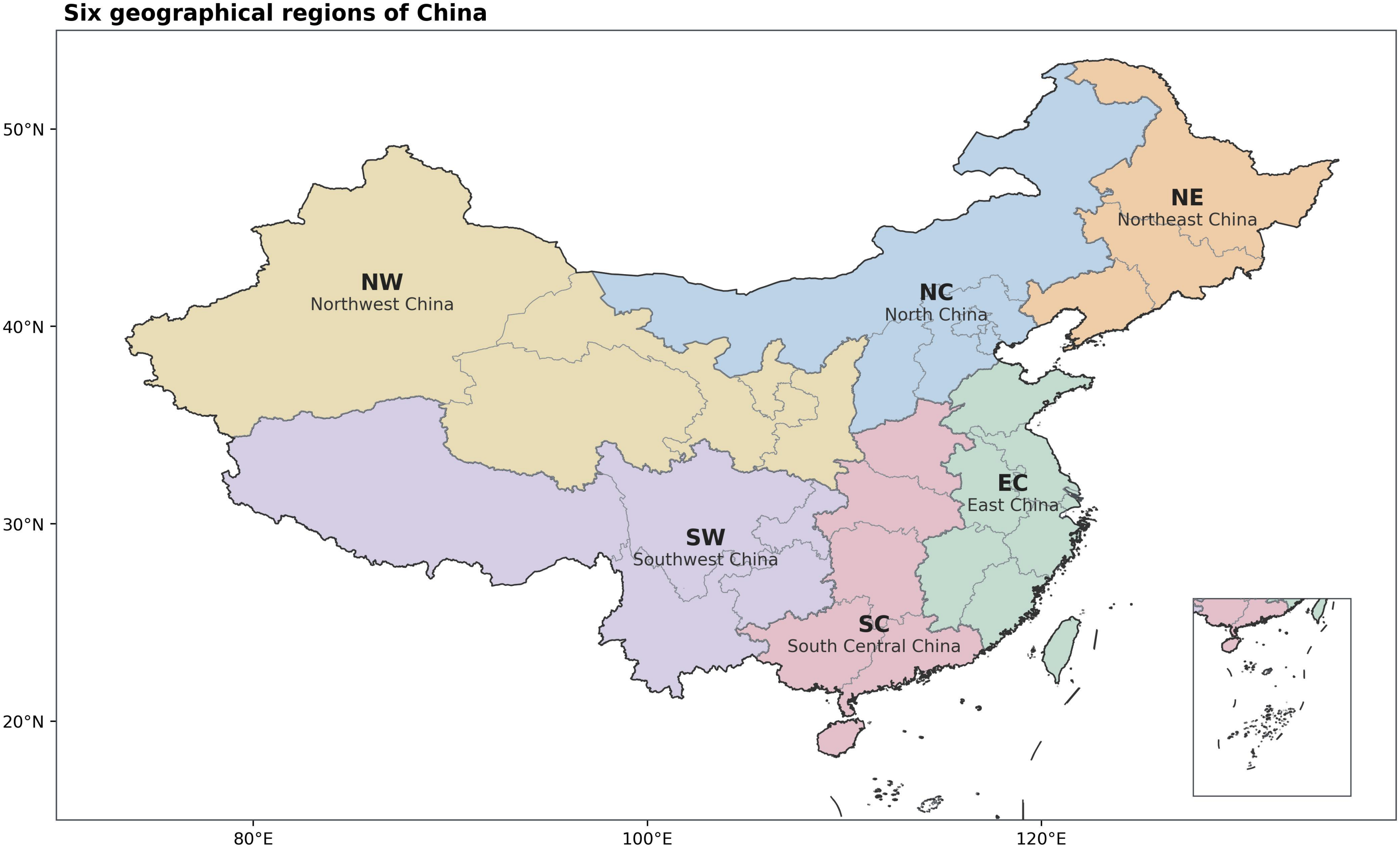

**Supplementary Fig. 3. Geographic regions for station-level summaries.** Map showing the six geographic regions used in Fig. 3: Northeast China (NE), North China (NC), East China (EC), South Central China (SC), Southwest China (SW) and Northwest China (NW). Regional boundaries were obtained from the OSGeo China data portal (https://osgeo.cn/data/dcbe8/).

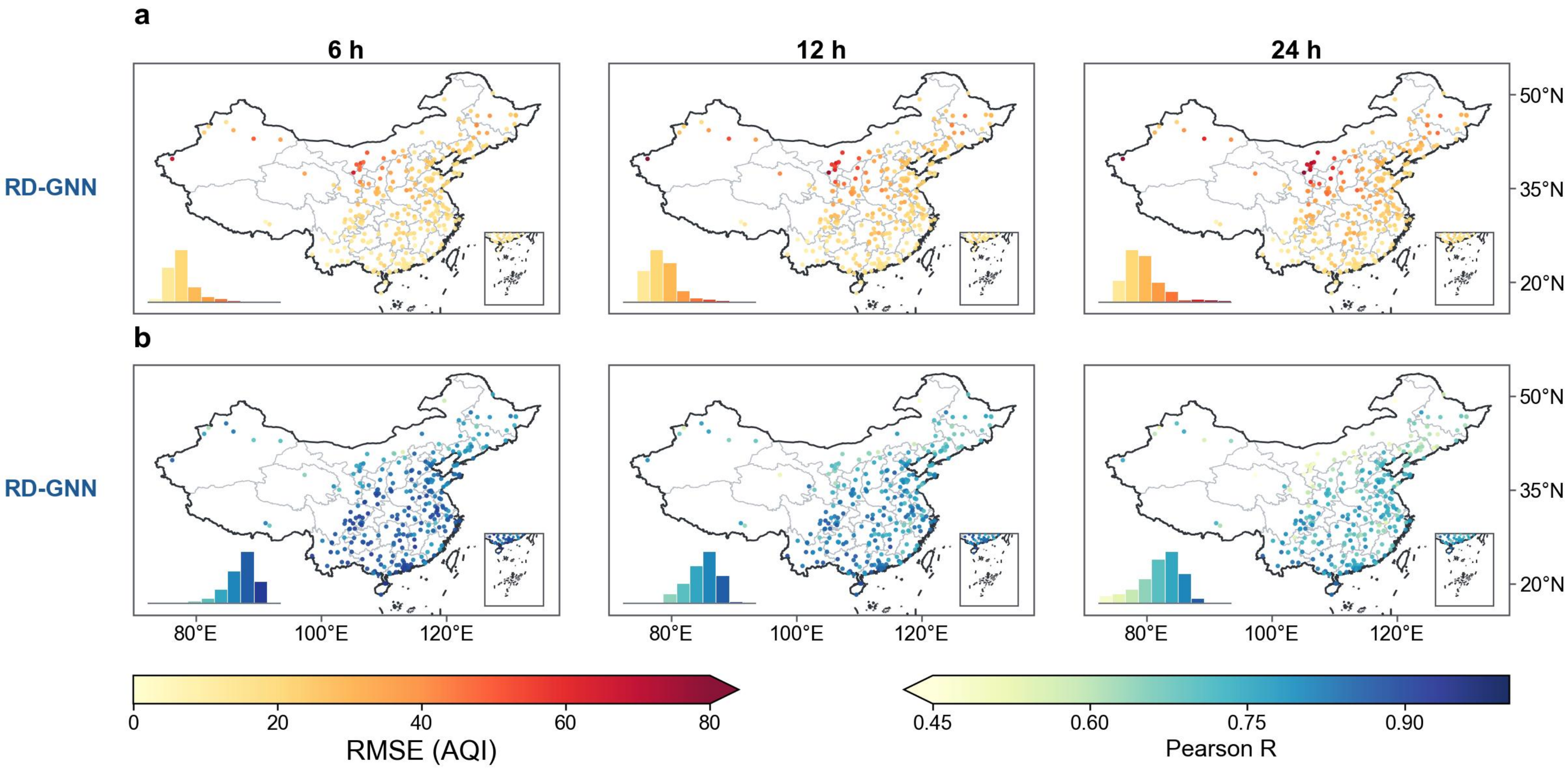

**Supplementary Fig. 4. Spatial forecast diagnostics for the AQI. a**, Maps showing station-level RMSE (in index units). **b**, Maps showing station-level Pearson’s r. Columns display RD-GNN forecasts at lead times of 6, 12 and 24 h. Each point summarizes valid prediction–observation pairs from 2025 at a given station and lead time, with a minimum of ten pairs required. Colour scales are shared across lead times within each metric. Inset histograms show the distribution of station-level values.

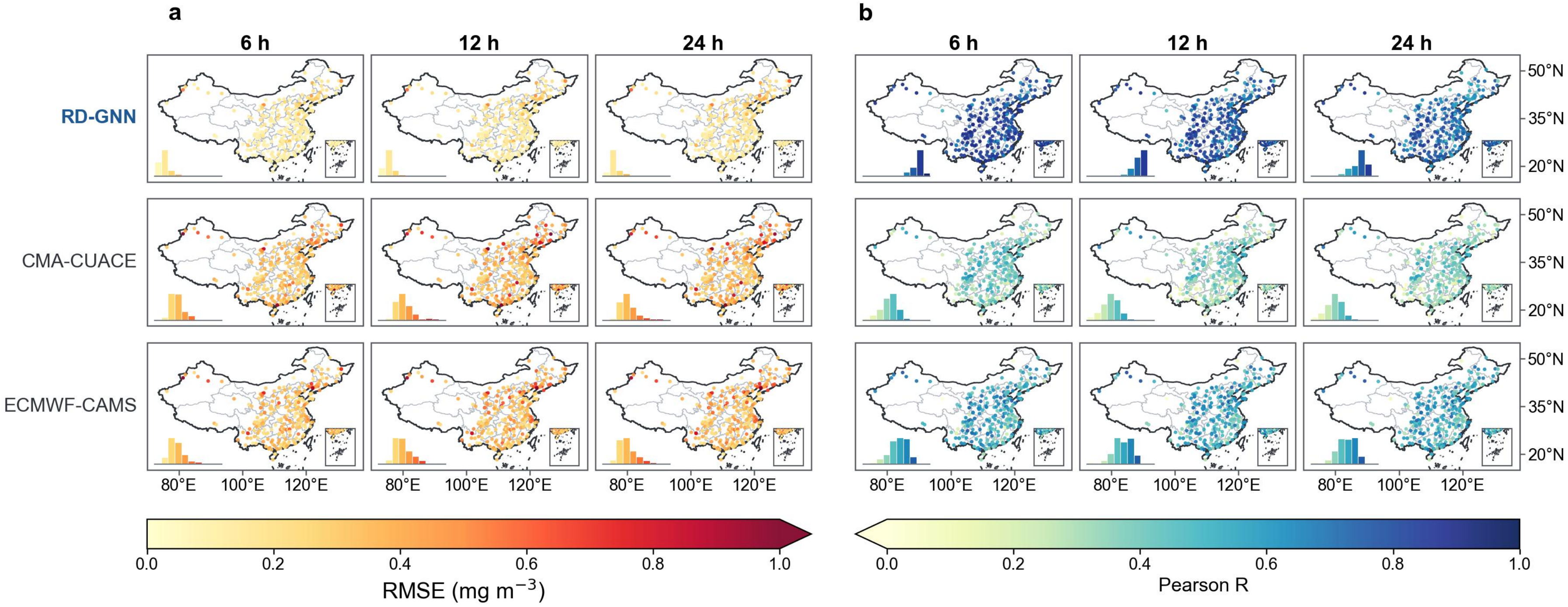

**Supplementary Fig. 5. Spatial forecast diagnostics for carbon monoxide.** **a**, Maps showing station-level RMSE (mg $m^{-3}$). **b**, Maps showing station-level Pearson’s r. Columns show lead times of 6, 12 and 24 h; rows identify RD-GNN and the available numerical products. Each point summarizes valid prediction–observation pairs from 2025 at a given station and lead time, requiring a minimum of ten pairs. Colour scales are shared across sources and lead times within each metric. Inset histograms show the distribution of station-level values.

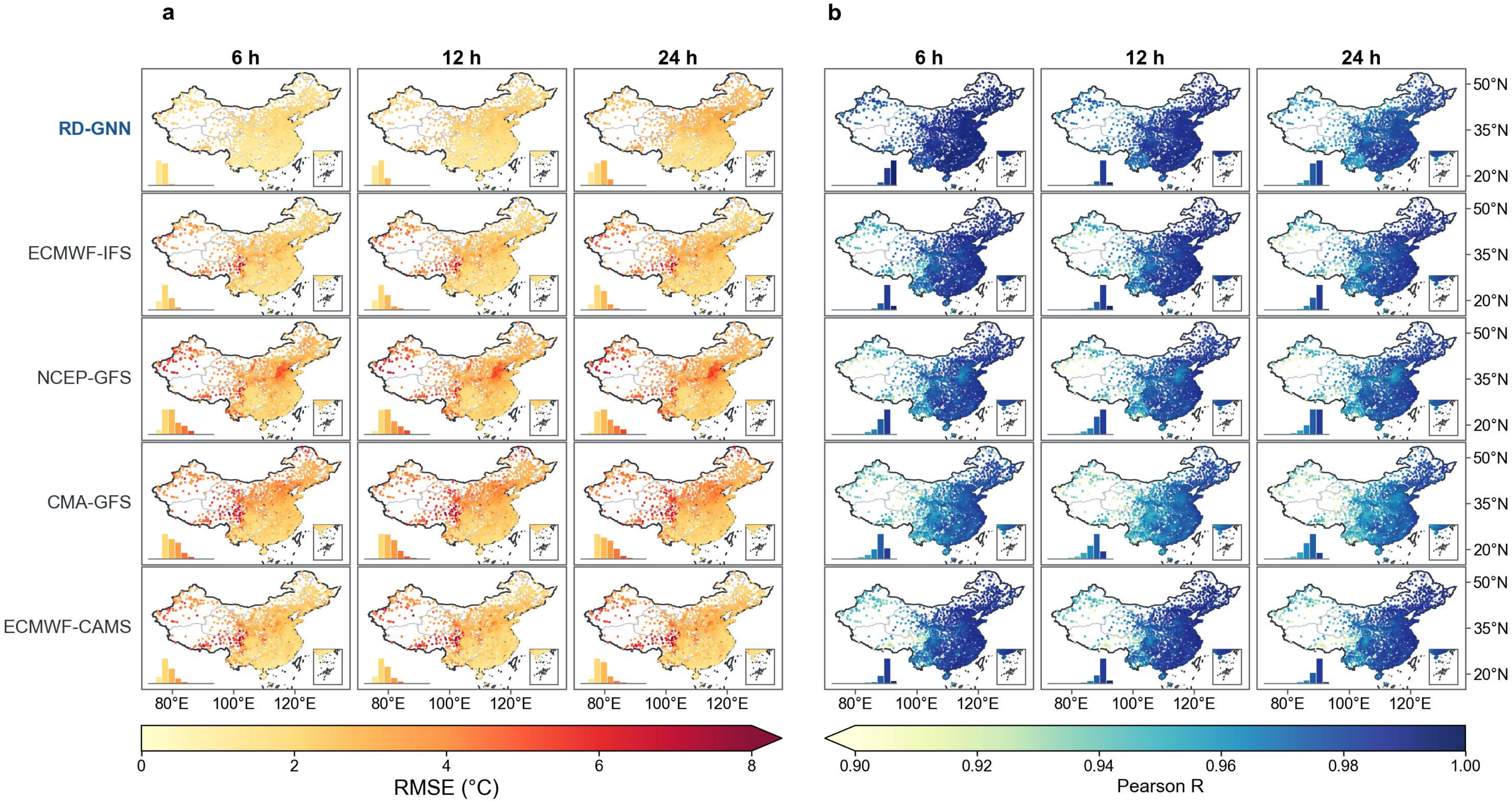

**Supplementary Fig. 6. Spatial forecast diagnostics for dew-point temperature.** **a**, Maps showing station-level RMSE (°C). **b**, Maps showing station-level Pearson’s r. Columns show lead times of 6, 12 and 24 h; rows identify RD-GNN and the available numerical products. Each point summarizes valid prediction–observation pairs from 2025 at a given station and lead time, requiring a minimum of ten pairs. Colour scales are shared across sources and lead times within each metric. Inset histograms show the distribution of station-level values.

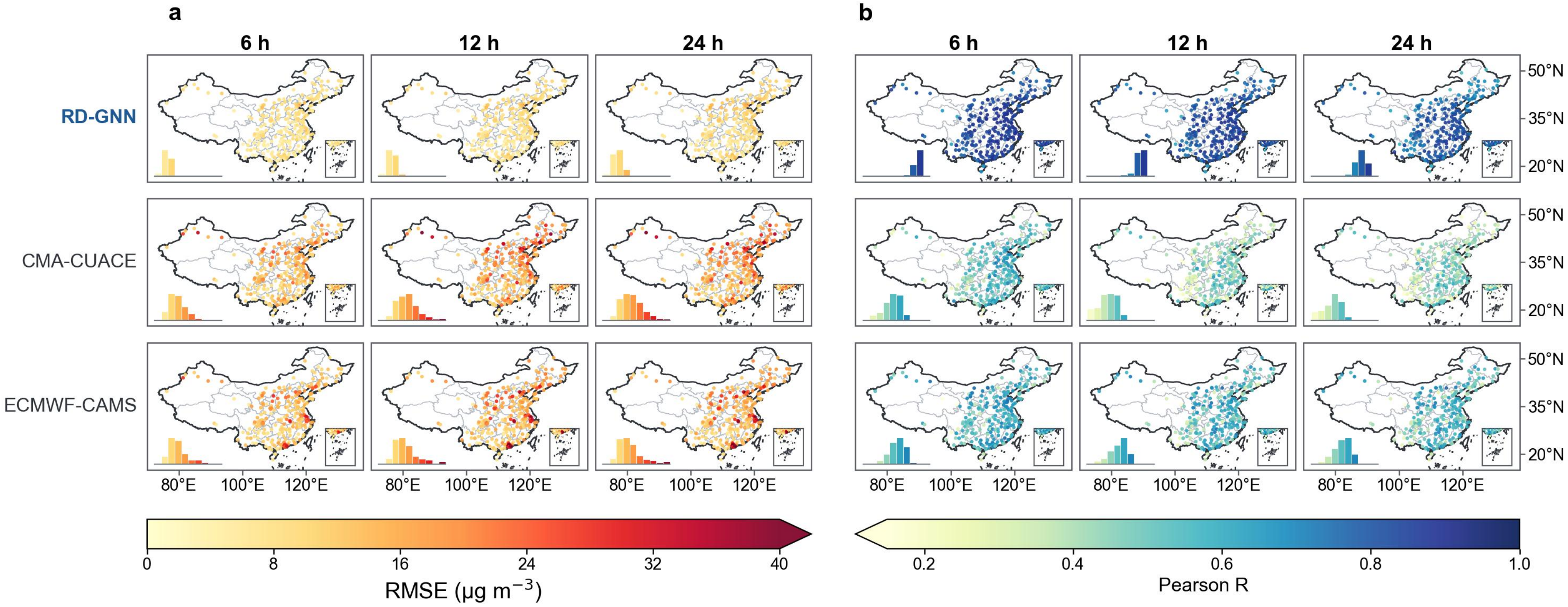

**Supplementary Fig. 7. Spatial forecast diagnostics for nitrogen dioxide.** **a**, Maps showing station-level RMSE (μg $m^{-3}$). **b**, Maps showing station-level Pearson’s r. Columns show lead times of 6, 12 and 24 h; rows identify RD-GNN and the available numerical products. Each point summarizes valid prediction–observation pairs from 2025 at a given station and lead time, requiring a minimum of ten pairs. Colour scales are shared across sources and lead times within each metric. Inset histograms show the distribution of station-level values.

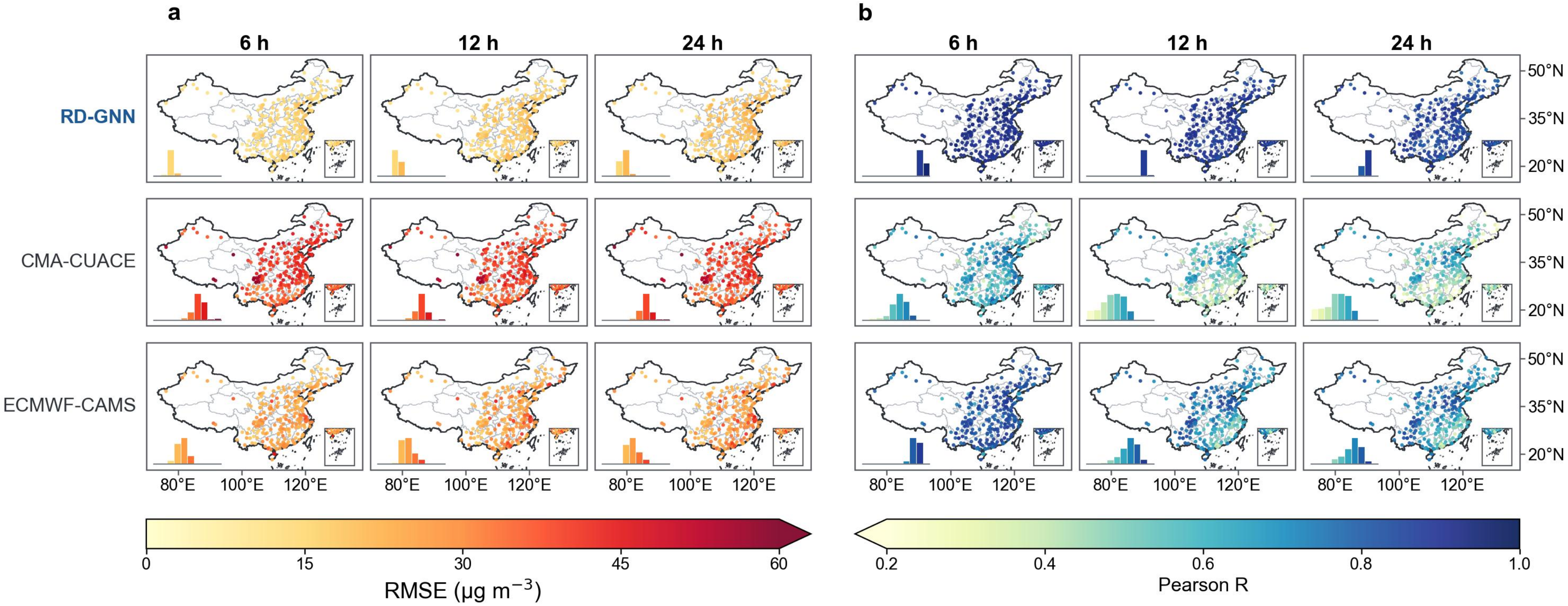

**Supplementary Fig. 8. Spatial forecast diagnostics for ozone.** **a**, Maps showing station-level RMSE (μg $m^{-3}$). **b**, Maps showing station-level Pearson’s r. Columns show lead times of 6, 12 and 24 h; rows identify RD-GNN and the available numerical products. Each point summarizes valid prediction–observation pairs from 2025 at a given station and lead time, requiring a minimum of ten pairs. Colour scales are shared across sources and lead times within each metric. Inset histograms show the distribution of station-level values.

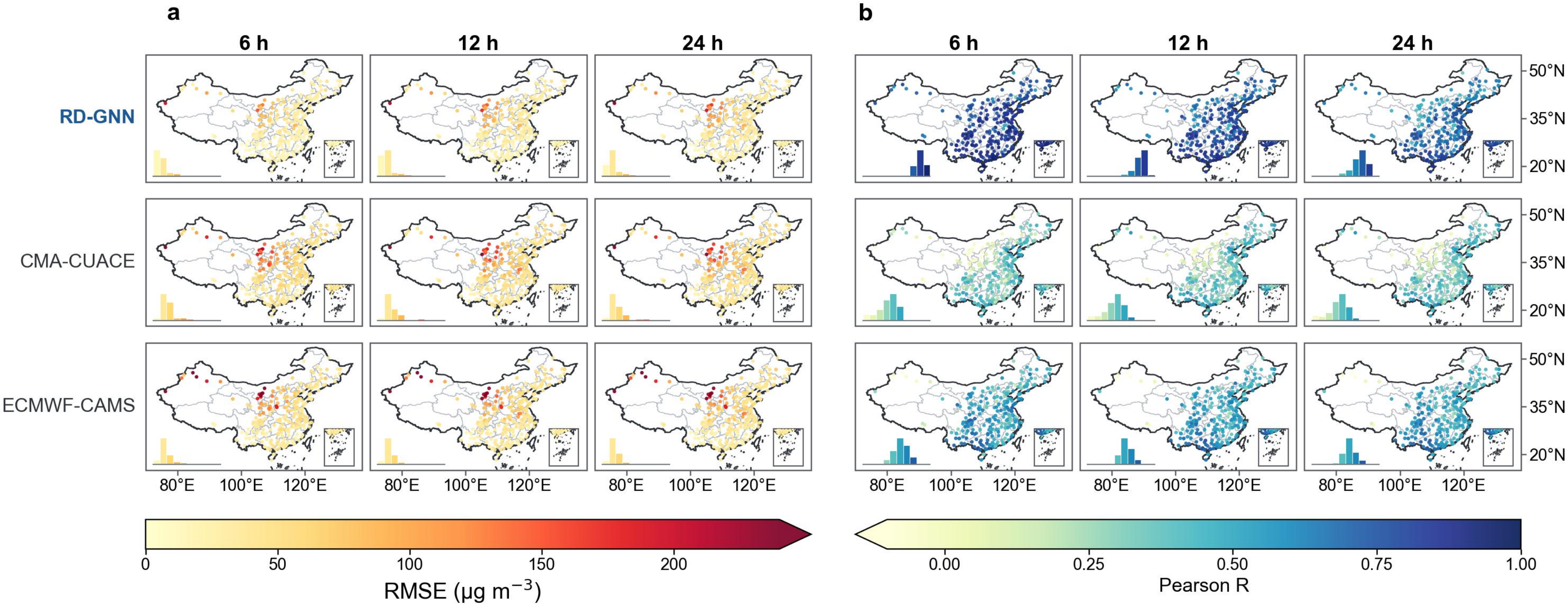

**Supplementary Fig. 9. Spatial forecast diagnostics for $PM_{10}$.** **a**, Maps showing station-level RMSE (µg $m^{-3}$). **b**, Maps showing station-level Pearson’s r. Columns show lead times of 6, 12 and 24 h; rows identify RD-GNN and the available numerical products. Each point summarizes valid prediction–observation pairs from 2025 at a given station and lead time, requiring a minimum of ten pairs. Colour scales are shared across sources and lead times within each metric. Inset histograms show the distribution of station-level values.

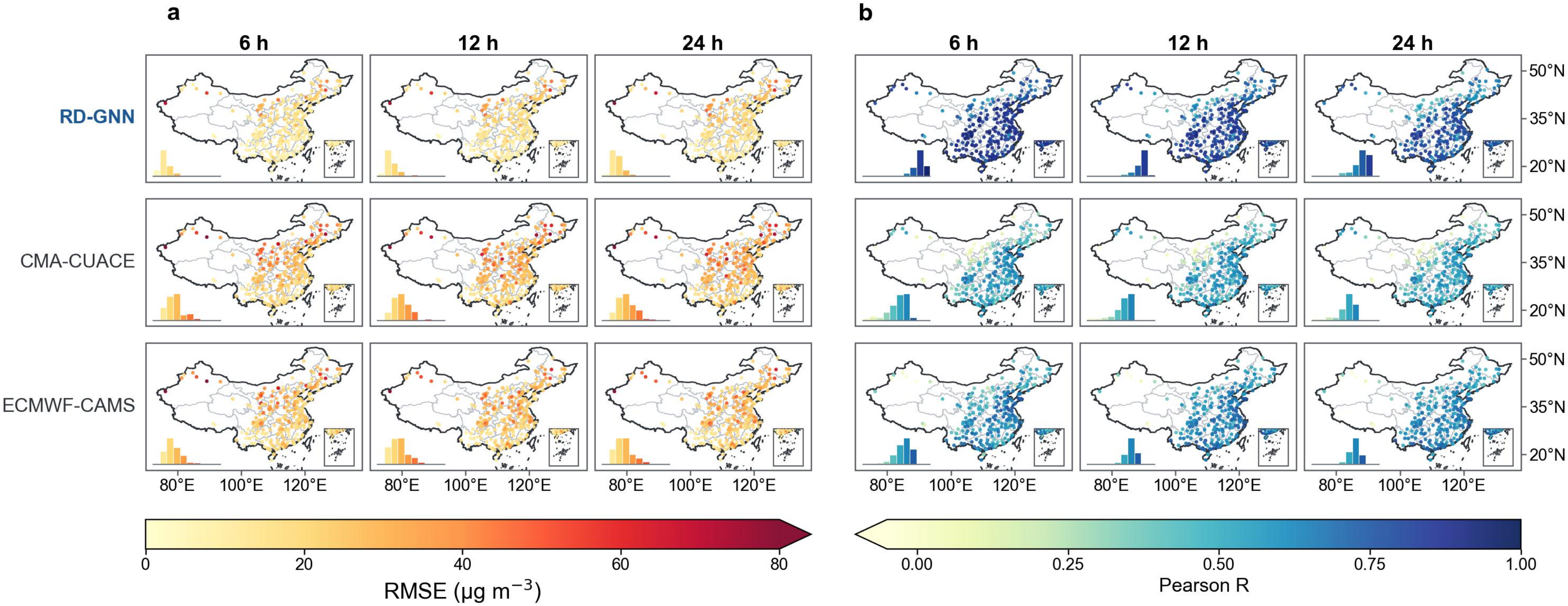

**Supplementary Fig. 10. Spatial forecast diagnostics for $PM_{2.5}$. a**, Maps showing station-level RMSE (μg $m^{-3}$). **b**, Maps showing station-level Pearson’s r. Columns show lead times of 6, 12 and 24 h; rows identify RD-GNN and the available numerical products. Each point summarizes valid prediction–observation pairs from 2025 at a given station and lead time, requiring a minimum of ten pairs. Colour scales are shared across sources and lead times within each metric. Inset histograms show the distribution of station-level values.

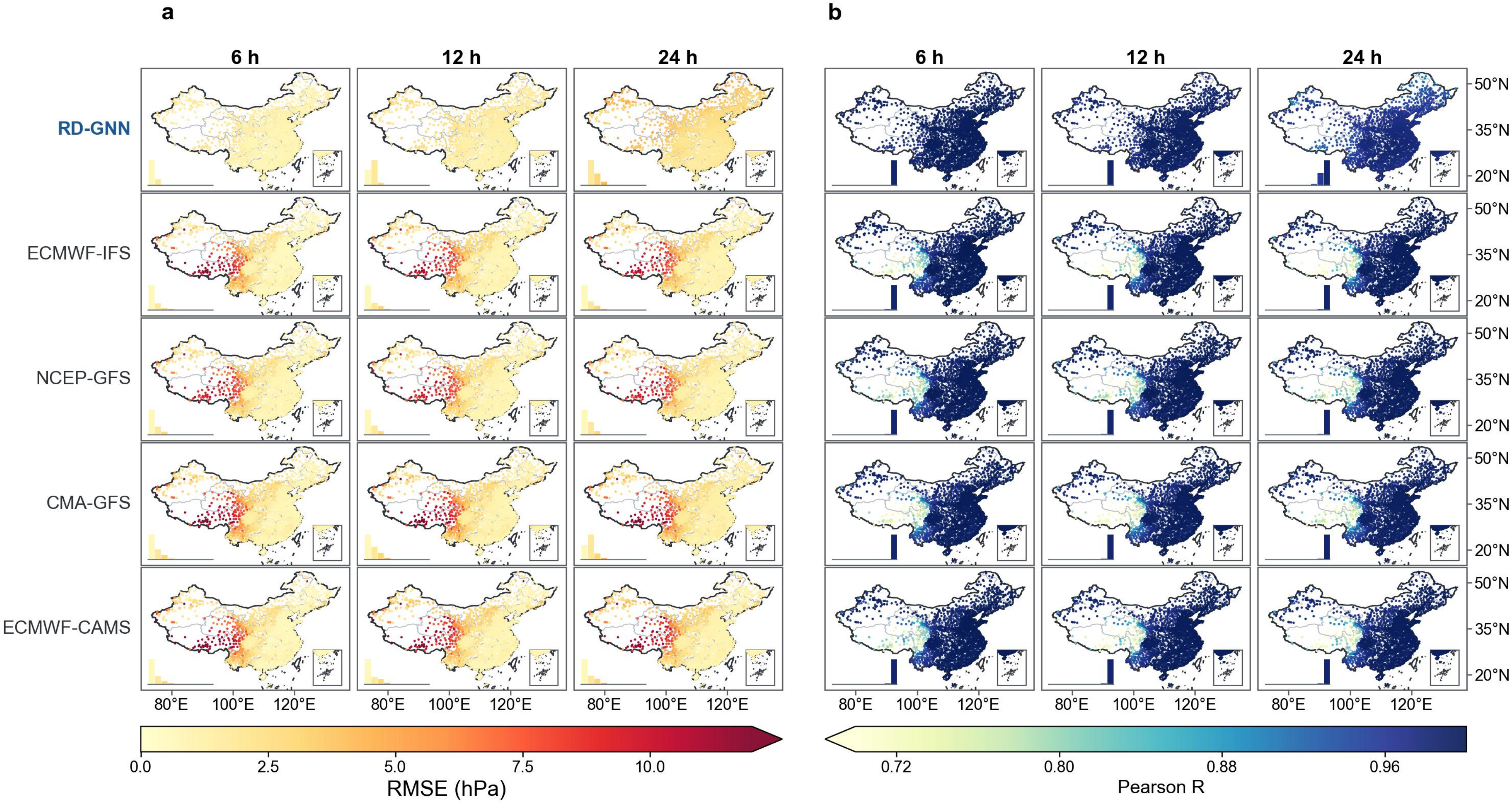

**Supplementary Fig. 11. Spatial forecast diagnostics for sea-level pressure.** **a**, Maps showing station-level RMSE (hPa). **b**, Maps showing station-level Pearson’s r. Columns show lead times of 6, 12 and 24 h; rows identify RD-GNN and the available numerical products. Each point summarizes valid prediction–observation pairs from 2025 at a given station and lead time, requiring a minimum of ten pairs. Colour scales are shared across sources and lead times within each metric. Inset histograms show the distribution of station-level values.

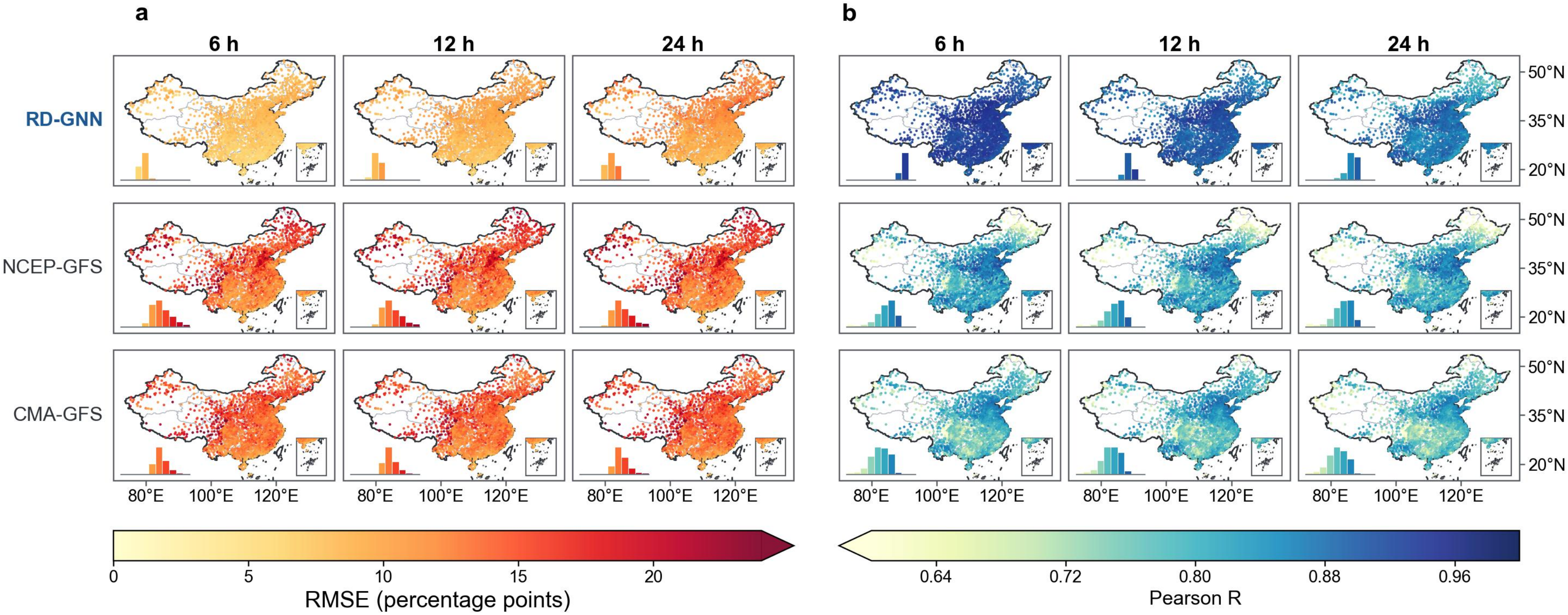

**Supplementary Fig. 12. Spatial forecast diagnostics for relative humidity.** **a**, Maps showing station-level RMSE (percentage points). **b**, Maps showing station-level Pearson’s r. Columns show lead times of 6, 12 and 24 h; rows identify RD-GNN and the available numerical products. Each point summarizes valid prediction–observation pairs from 2025 at a given station and lead time, requiring a minimum of ten pairs. Colour scales are shared across sources and lead times within each metric. Inset histograms show the distribution of station-level values.

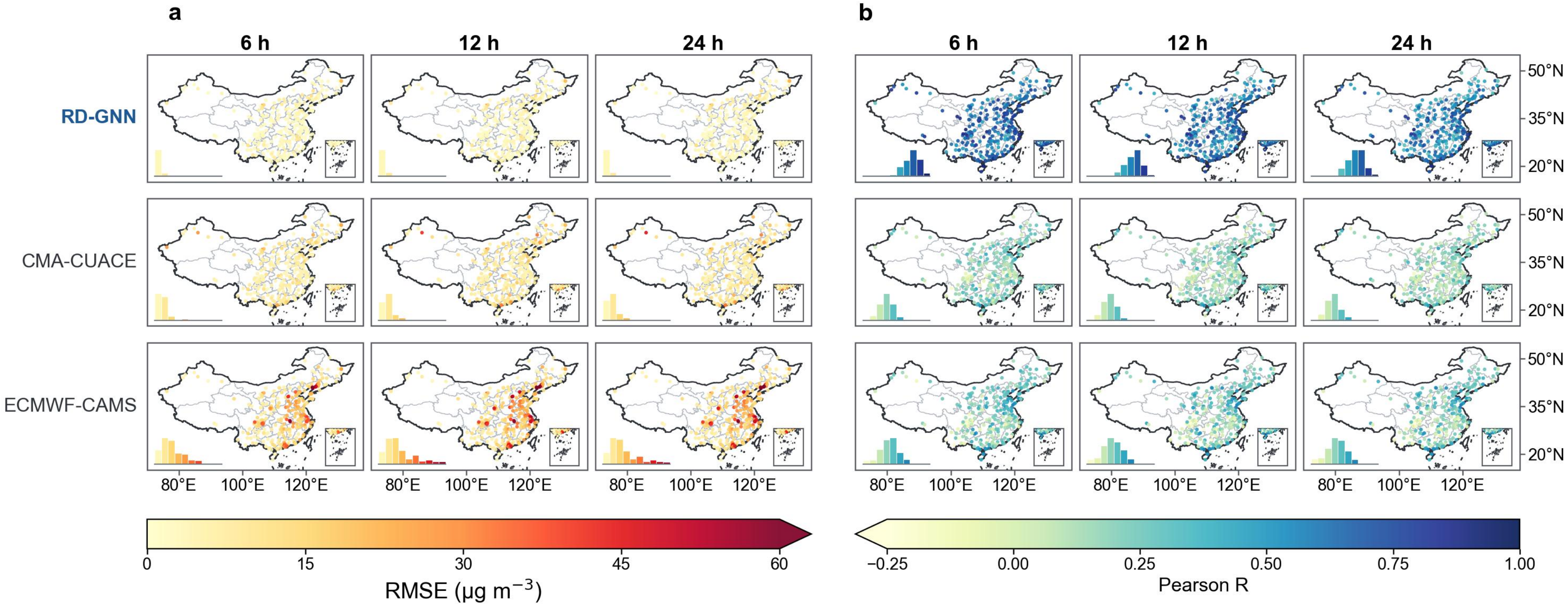

**Supplementary Fig. 13. Spatial forecast diagnostics for sulfur dioxide.** **a**, Maps showing station-level RMSE (μg $m^{-3}$). **b**, Maps showing station-level Pearson’s r. Columns show lead times of 6, 12 and 24 h; rows identify RD-GNN and the available numerical products. Each point summarizes valid prediction–observation pairs from 2025 at a given station and lead time, requiring a minimum of ten pairs. Colour scales are shared across sources and lead times within each metric. Inset histograms show the distribution of station-level values.

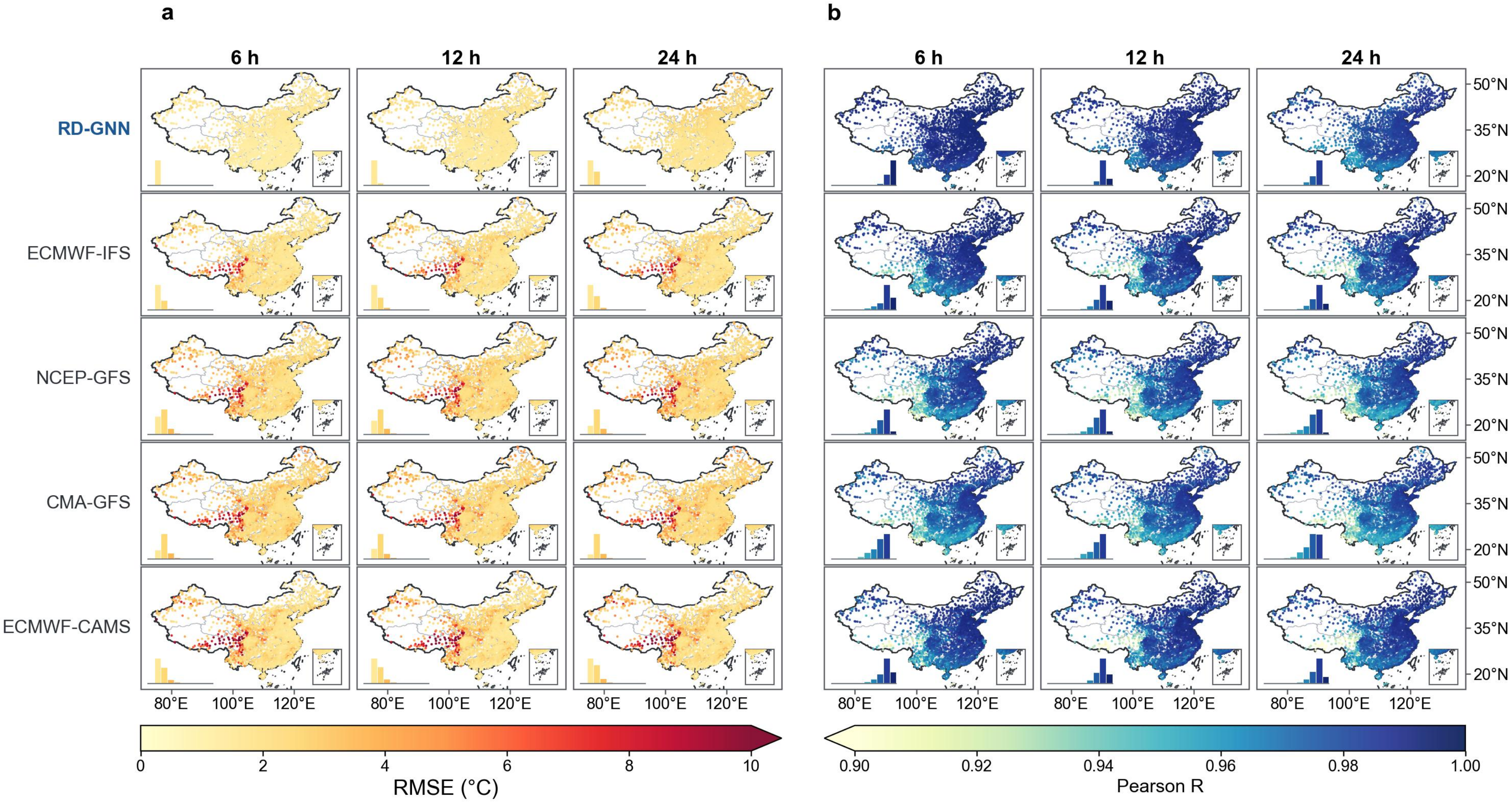

**Supplementary Fig. 14. Spatial forecast diagnostics for temperature. a**, Maps showing station-level RMSE (°C). **b**, Maps showing station-level Pearson’s r. Columns show lead times of 6, 12 and 24 h; rows identify RD-GNN and the available numerical products. Each point summarizes valid prediction–observation pairs from 2025 at a given station and lead time, requiring a minimum of ten pairs. Colour scales are shared across sources and lead times within each metric. Inset histograms show the distribution of station-level values.

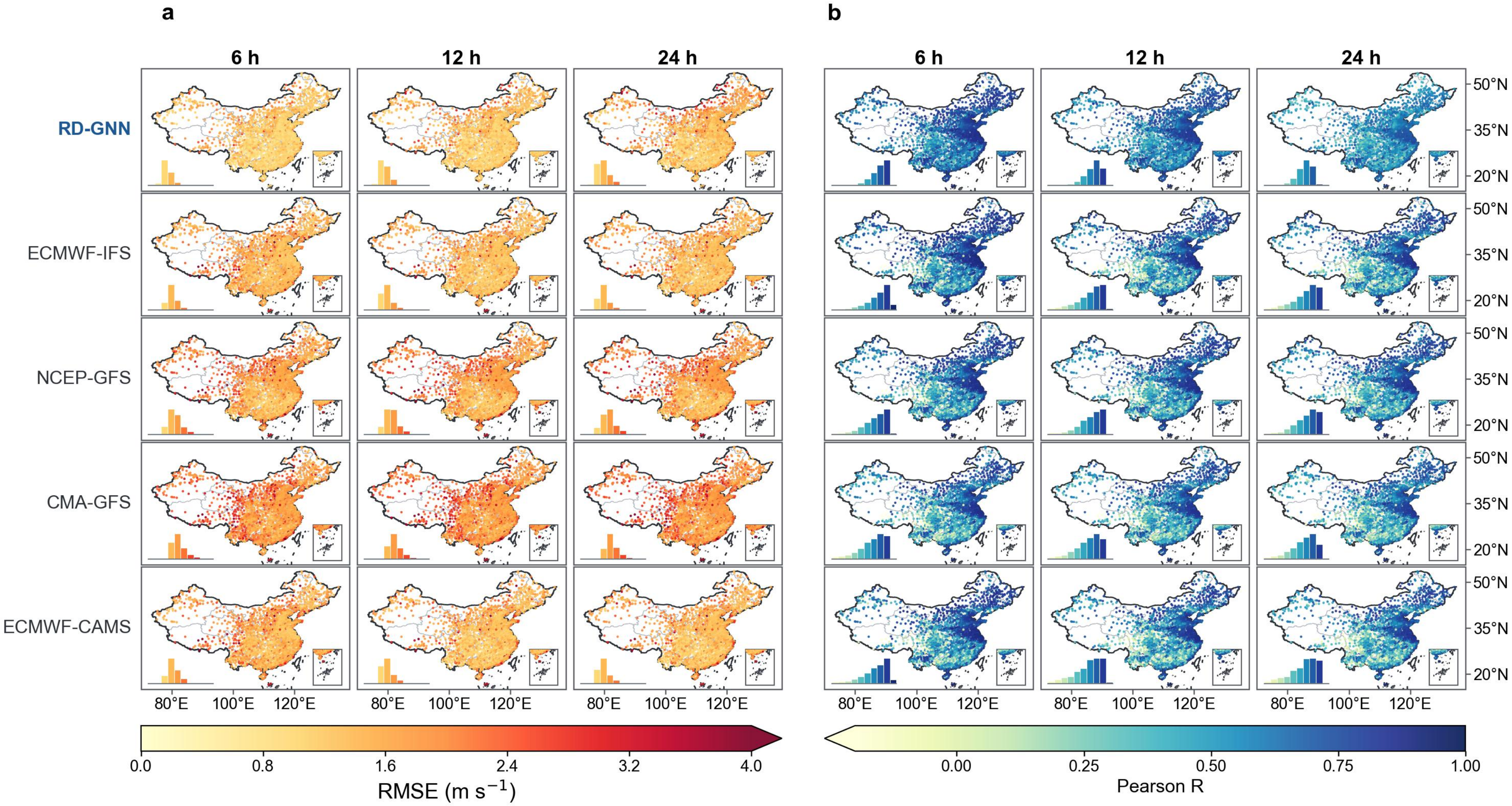

**Supplementary Fig. 15. Spatial forecast diagnostics for zonal wind.** **a**, Maps showing station-level RMSE (m $s^{-1}$). **b**, Maps showing station-level Pearson’s r. Columns show lead times of 6, 12 and 24 h; rows identify RD-GNN and the available numerical products. Each point summarizes valid prediction–observation pairs from 2025 at a given station and lead time, requiring a minimum of ten pairs. Colour scales are shared across sources and lead times within each metric. Inset histograms show the distribution of station-level values.

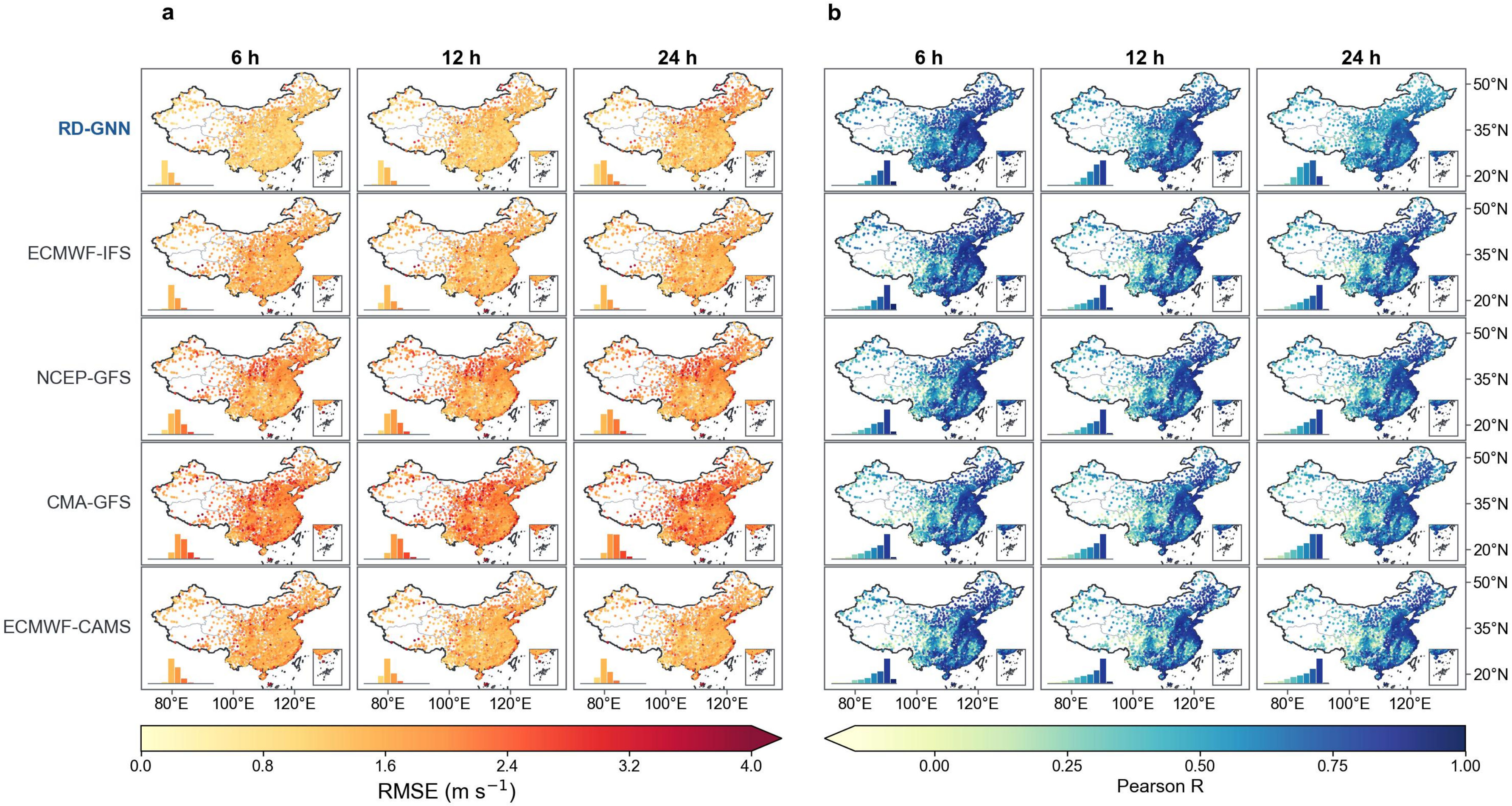

**Supplementary Fig. 16. Spatial forecast diagnostics for meridional wind.** **a**, Maps showing station-level RMSE (m $s^{-1}$). **b**, Maps showing station-level Pearson’s r. Columns show lead times of 6, 12 and 24 h; rows identify RD-GNN and the available numerical products. Each point summarizes valid prediction–observation pairs from 2025 at a given station and lead time, requiring a minimum of ten pairs. Colour scales are shared across sources and lead times within each metric. Inset histograms show the distribution of station-level values.

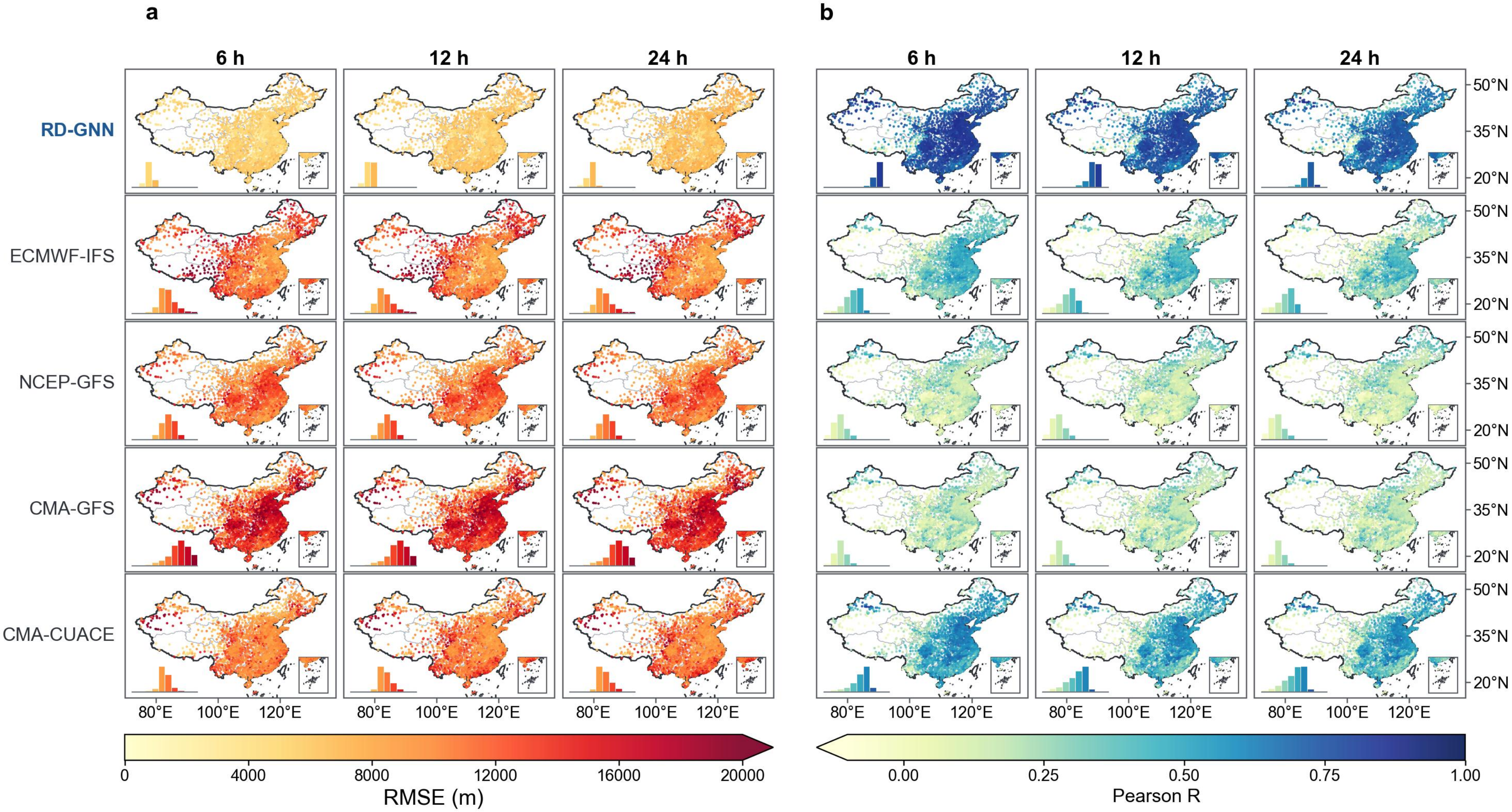

**Supplementary Fig. 17. Spatial forecast diagnostics for horizontal visibility.** **a**, Maps showing station-level RMSE (m). **b**, Maps showing station-level Pearson’s r. Columns show lead times of 6, 12 and 24 h; rows identify RD-GNN and the available numerical products. Each point summarizes valid prediction–observation pairs from 2025 at a given station and lead time, requiring a minimum of ten pairs. Colour scales are shared across sources and lead times within each metric. Inset histograms show the distribution of station-level values.

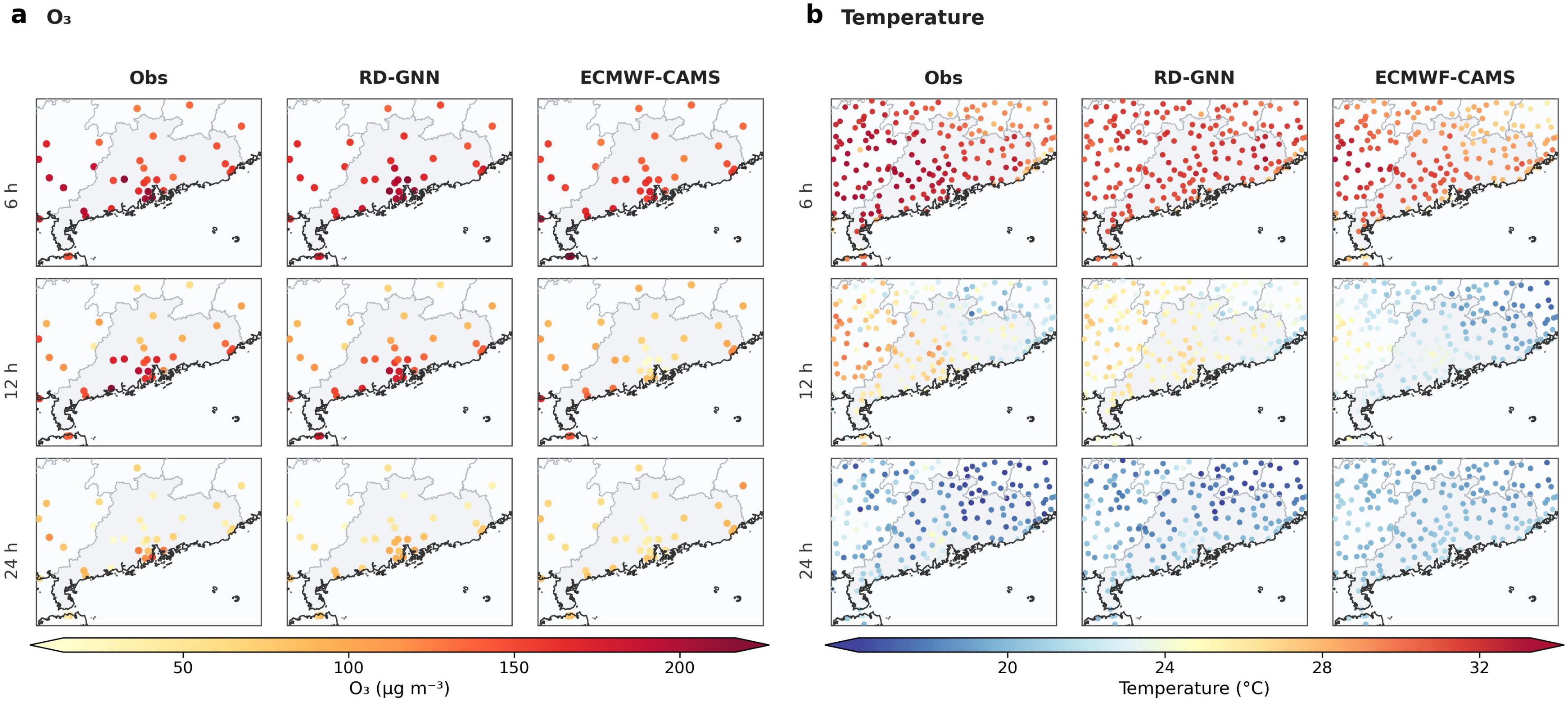

**Supplementary Fig. 18. Regional forecasts for the Guangzhou heat–ozone episode.** Forecasts were initialized at 00:00 UTC on 15 April 2025, corresponding to **Fig. 4g**. **a**, Maps showing $O_3$ concentrations (μg $m^{-3}$). **b**, Maps showing temperature (°C). Columns show observations, RD-GNN and ECMWF-CAMS; rows show lead times of 6, 12 and 24 h. Points denote station values within the displayed regional view. Each variable uses a shared colour scale across sources and lead times.

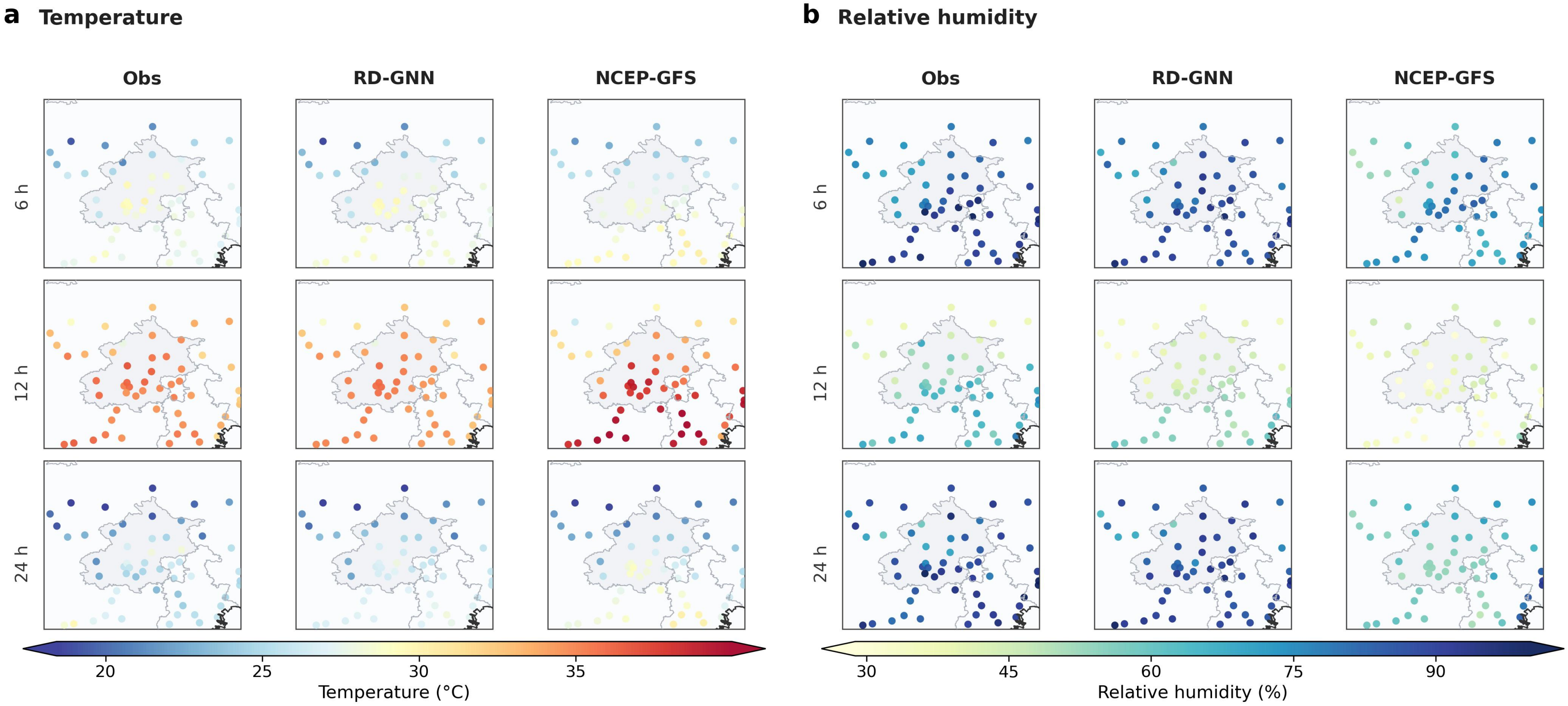

**Supplementary Fig. 19. Regional forecasts for the Beijing heat–humidity episode.** Forecasts were initialized at 18:00 UTC on 5 August 2025, corresponding to **Fig. 4h**. **a**, Maps showing temperature (°C). **b**, Maps showing relative humidity (%). Columns show observations, RD-GNN and NCEP-GFS; rows show lead times of 6, 12 and 24 h. Points denote station values within the displayed regional view. Each variable uses a shared colour scale across sources and lead times.

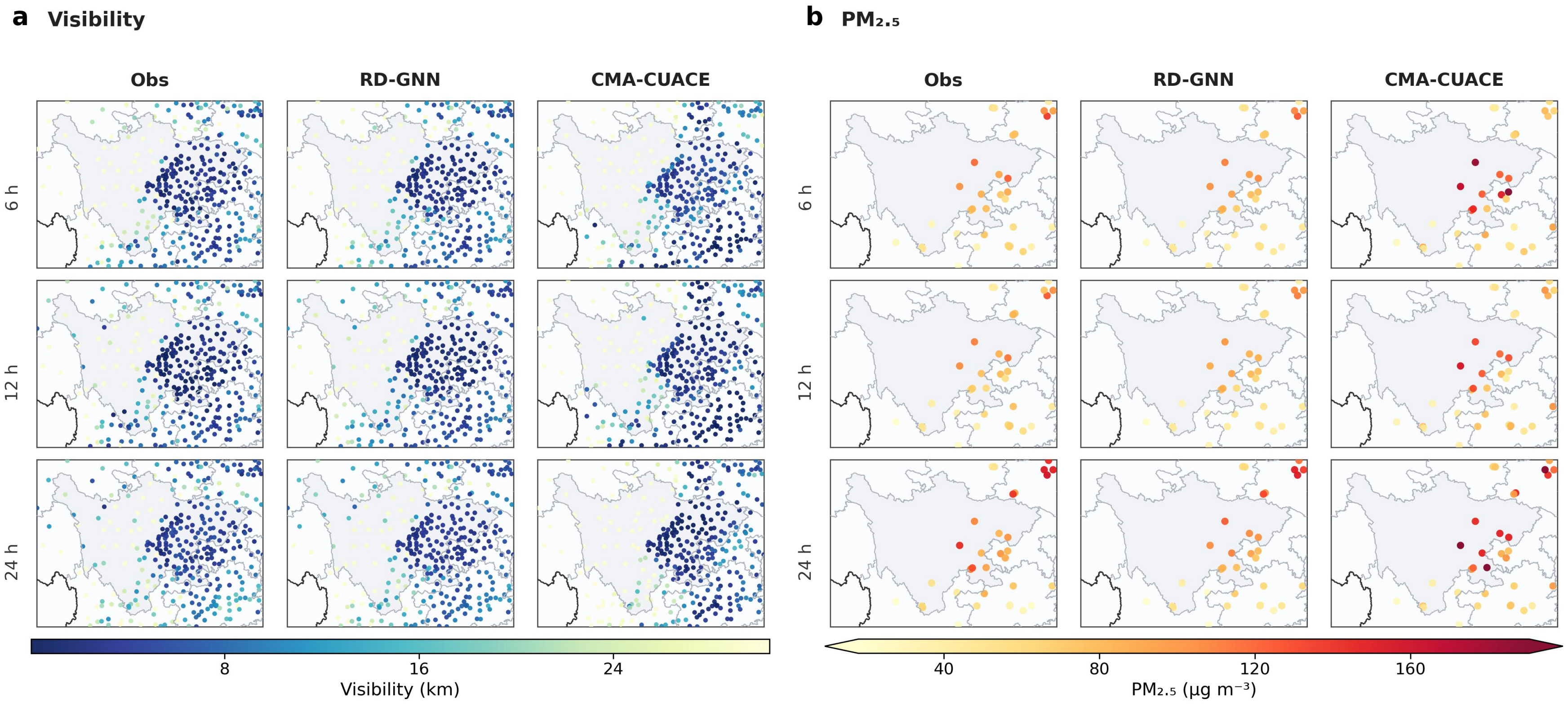

**Supplementary Fig. 20. Regional forecasts for the Chengdu particulate matter–low-visibility episode.** Forecasts were initialized at 12:00 UTC on 17 December 2025, corresponding to **Fig. 4i**. **a**, Maps showing horizontal visibility (km). **b**, Maps showing $PM_{2.5}$ concentrations (μg $m^{-3}$). Columns show observations, RD-GNN and CMA-CUACE; rows show lead times of 6, 12 and 24 h. Points denote station values within the displayed regional view. Each variable uses a shared colour scale across sources and lead times.

# Supplementary references